\documentclass[sigconf,nonacm]{acmart}
\usepackage{listings}
\usepackage{tikz}
\usepackage{adjustbox}
\usetikzlibrary{arrows.meta}

\newcommand{\rng}[1]{{\color{black!60}\tiny #1}}
\definecolor{cgood}{RGB}{0,125,35}
\definecolor{cwarn}{RGB}{180,95,0}
\definecolor{cpoor}{RGB}{175,25,25}
\newcommand{\cg}[1]{{\color{cgood}#1}}
\newcommand{\cw}[1]{{\color{cwarn}#1}}
\newcommand{\cp}[1]{{\color{cpoor}#1}}

\title{SAGE: Schema-Aware Generation of Differentially Private Synthetic Tabular Data with Small Language Models}

\author{Antonio Pelusi}
\affiliation{\institution{University of Insubria}\city{Varese}\country{Italy}}
\email{apelusi3@uninsubria.it}
\author{Stefano Braghin}
\affiliation{\institution{IBM Research}\city{Dublin}\country{Ireland}}
\email{stefanob@ie.ibm.com}
\author{Alberto Trombetta}
\affiliation{\institution{University of Insubria}\city{Varese}\country{Italy}}
\email{alberto.trombetta@uninsubria.it}

\begin{document}

\begin{abstract}
Sensitive tabular records, such as clinical, financial, or census data, are valuable for research but often cannot be shared. Synthetic data is an alternative, and differential privacy (DP) limits the influence that any single record can have on the synthetic table. We present SAGE, a configurable pipeline that turns small language models (SLMs) into tabular data synthesizers with optional DP, designed to keep the generated records valid even under the noise of DP training. SAGE serializes each record as a JSON object inside the chat template of an instruction-tuned SLM, fine-tunes it with low-rank adapters (LoRA), optionally with DP-SGD under a R\'enyi accountant, and generates data with a schema-aware rejection loop that discards every invalid sample, so that the released table conforms to the typed schema by construction. An automatic validation module scores fidelity, privacy, and utility, including a membership inference attack. As an example of use, we run SAGE on eight SLMs and one large language model (LLM) as a control, four public benchmarks, and four DP levels plus a run without DP (180 configurations), and compare it with two baselines, CTGAN and GReaT. On average 99.1\% of generated samples are accepted (they pass the schema checks and do not repeat an earlier synthetic record), and 98.7\% at $\varepsilon=1$. On the released table, the membership inference attack stays close to random guessing (AUC 0.48 to 0.51), with and without DP. A loss attack with access to the model, used as a reference outside the release setting, falls from 0.518 without DP to 0.497--0.501 with DP (lower at $\varepsilon=1$ in 35 of 36 model-dataset pairs), a trend that the attack on the table does not show. Downstream utility reaches 96.7\% of the real-data score without DP and 85.8\% at $\varepsilon=1$; without DP it is above that of CTGAN on all four benchmarks and above that of GReaT on two. Across models, the 20 billion parameter LLM with reasoning does not outperform the SLMs, which run without reasoning.
\end{abstract}


\maketitle

\section{Introduction}
\label{sec:intro}

Tabular data is a common form in which personal information is stored: patient records, loan applications, census responses, and customer histories all live in tables. Sharing such tables is valuable for research, software testing, collaboration between institutions, and model building, but it is often forbidden or risky. Removing identifiers is not enough, because combinations of ordinary attributes can single out individuals~\cite{sweeney2000simple} and because knowing that a record was in a dataset can itself be sensitive, which is what membership inference attacks try to establish for the data used to train a model~\cite{shokri2017membership}. Synthetic data offers a way out only if the generator comes with a guarantee that bounds what the output reveals about any single record. Differential privacy (DP)~\cite{dwork2006calibrating,dwork2014algorithmic} provides such a guarantee, and, in machine learning and privacy, training a generative model with DP-SGD~\cite{abadi2016deep} is a standard route to it.

\paragraph{Relevance to real-world privacy.}
The target user is a data custodian, such as a hospital, a bank, or a statistical office, that holds a sensitive table and wants to protect it by releasing a synthetic version with a formal guarantee. One configuration file describes the table and the DP budget, and the pipeline trains, samples, and validates from that file.

Tabular synthesis is hard for generic generative models because columns have heterogeneous types, categorical domains are imbalanced, and numeric columns are multimodal~\cite{xu2019modeling}. Language models offer a different route: a row becomes a short piece of structured text, and the model learns the joint distribution by learning to write rows~\cite{borisov2023language}. Under DP, the noise of private training is reported to affect how well a language model follows a rigid output format~\cite{tran2024differentially}, so keeping every record valid is the requirement that shapes the design of the pipeline we present.

This paper presents SAGE (Schema-Aware Generation Engine), a configurable pipeline that turns small language models (SLMs) into tabular data synthesizers, with optional differential privacy. A LoRA adapter trains millions of parameters instead of billions, which suits DP-SGD (Section~\ref{sec:background}) and keeps memory use low. The contribution is an end-to-end pipeline, from raw table to validated synthetic table, with these components:\\
(i) \textbf{A generation procedure designed for a high acceptance rate} (Section~\ref{sec:generation}). A typed schema in the prompt, structured serialization in the chat template of the model, completion-only loss, truncated sampling, and a rejection loop that checks every sample against the schema are meant to keep the acceptance rate high, even under DP noise (Section~\ref{sec:results} reports the rates obtained).\\
(ii) \textbf{DP adaptation of SLMs with LoRA}~\cite{hu2022lora} (Section~\ref{sec:dp}), using per-sample clipping, Poisson subsampling~\cite{abadi2016deep}, and a R\'enyi accountant~\cite{mironov2017renyi}. Logical and physical batch sizes are decoupled, so the DP accounting does not depend on the memory of the machine and the same configuration can trade GPU memory for run time (Section~\ref{sec:generation}).\\
(iii) \textbf{A configurable typed schema and optional components} such as conditional generation, extra constraints, a synthetic duplicate filter, and a zero-shot in-context learning (ICL) mode that skips training. Section~\ref{sec:dp_guarantee} states which options the $(\varepsilon,\delta)$ guarantee covers.\\
(iv) \textbf{A validation module} for fidelity, privacy, and utility, including a membership inference attack based on distance to the closest record (DCR-MIA) (Section~\ref{sec:validation}).\\
(v) \textbf{An example deployment} with eight SLMs and one LLM as a control, four public benchmarks, and four DP levels plus a run without DP (180 configurations), compared with two baselines, CTGAN (not based on a language model) and GReaT (based on one), and complemented by two tests that assume access to the model (Sections~\ref{sec:setup} and~\ref{sec:results}).

\emph{Availability.}
The code of the generation and validation modules, the scripts that aggregate the results, and the configuration files of the example deployment (under \texttt{supplementary/configs/}) are available under the Apache-2.0 license at \url{https://github.com/antoniopelusi/sage}~\cite{Pelusi_SAGE_Schema-Aware_Generation_2026}. We plan to keep the repository available. The datasets and the models are public.

\section{Related work}
\label{sec:related}

Tabular data synthesis has followed three lines. Marginal-based methods fit a distribution to noisy low-dimensional marginals. PrivBayes~\cite{zhang2017privbayes} builds a Bayesian network over the attributes, perturbs low-dimensional marginals with noise to satisfy DP, and samples records from the resulting distribution. MST~\cite{mckenna2021winning} and AIM~\cite{mckenna2022aim} select a set of low-dimensional marginals, measure them with noise, and generate records consistent with the noisy measurements; AIM selects the marginals adaptively. Methods based on generative adversarial networks (GANs) train a generator on the table. CTGAN~\cite{xu2019modeling} is a GAN for mixed-type tables: it transforms numeric columns with mode-specific normalization and conditions the generator on categories to handle imbalanced columns. PATE-GAN~\cite{jordon2019pategan} applies the PATE framework to a GAN to make the generator differentially private, and DP-CTGAN~\cite{fang2022dpctgan} incorporates DP into CTGAN.

Language-model-based methods write each row as text. GReaT~\cite{borisov2023language} replaces the transformations of CTGAN with a textual encoding of each row and fine-tunes a pretrained language model to write rows, which shows that language models can model heterogeneous tables. The closest works to ours are DP-LLMTGen~\cite{tran2024differentially} and DP-2Stage~\cite{afonja2024dp2stage}. DP-LLMTGen finds that DP fine-tuning of a language model with the standard cross entropy loses the tabular format, and addresses it with a two-stage fine-tuning (a non-private stage on a random table built from public knowledge of the schema, which teaches the format, followed by DP training on the private table) and a modified loss that weights format and value tokens and adds a numerical term. DP-2Stage similarly separates a non-private stage on a pseudo dataset, which learns the table structure, from DP fine-tuning on the private table, so that the privacy budget is not spent on relearning the format.

SAGE belongs to the third line. It takes the textual encoding of GReaT~\cite{borisov2023language} as its foundation and keeps the per-type treatment of CTGAN~\cite{xu2019modeling} as a typed schema declared by the user. On this base it adds parameter-efficient adaptation, DP training with accounting, validity checks at generation, and a validation module with a membership inference attack. It keeps a single training stage with the standard cross entropy on the completion tokens, and places the format information in the prompt (a schema with types, bounds, and categories), in the chat template with fenced JSON, and in a rejection loop that checks every record. SAGE also states which options the guarantee covers.

A complementary line concerns the empirical evaluation of synthetic data. Distance-to-closest-record statistics are widely used but do not reliably track membership-inference success~\cite{yao2025dcr,ganev2023inadequacy}. Membership inference was studied for trained models by Shokri et al.~\cite{shokri2017membership}; loss-based attacks~\cite{yeom2018privacy} and extractable memorization~\cite{carlini2023quantifying} provide model-access references, while attacks that need only the released table match the release setting considered here. Downstream utility is commonly measured by train-on-synthetic, test-on-real~\cite{esteban2017real}. SAGE combines these measurements in one validation module and treats them as complements to, not substitutes for, the DP guarantee.

\section{Background and threat model}
\label{sec:background}

\paragraph{Small language models and LoRA.}
We call \emph{small language models} the instruction-tuned decoder-only transformers with fewer than $10$ billion parameters. A table has a narrow vocabulary, a known schema, and records a few hundred tokens long; we therefore study small models. LoRA~\cite{hu2022lora} freezes the pretrained weights $W_0\in\mathbb{R}^{d\times k}$ of selected layers and learns an update $\Delta W=\frac{\alpha}{r}BA$ with rank $r\ll\min(d,k)$. Depending on the model, the adapter has between 1.5 and 17 million trainable parameters, which matters for DP: the noise norm of DP-SGD grows with the number of trainable parameters, and parameter-efficient fine-tuning gives better utility at lower training cost than earlier private fine-tuning methods~\cite{yu2022differentially}.

\paragraph{Differential privacy.}
A mechanism $\mathcal{M}$ is $(\varepsilon,\delta)$-DP if $\Pr[\mathcal{M}(D)\in S]\le e^{\varepsilon}\Pr[\mathcal{M}(D')\in S]+\delta$ for all datasets $D,D'$ that differ in one record and all output sets $S$~\cite{dwork2014algorithmic}. DP is closed under post-processing~\cite{dwork2014algorithmic}. DP-SGD~\cite{abadi2016deep} samples examples with probability $q$ (Poisson subsampling), clips per-example gradients to norm $C$, and adds noise $\mathcal{N}(0,\sigma^2C^2I)$; we use the R\'enyi accountant~\cite{mironov2017renyi} of Opacus~\cite{yousefpour2021opacus}.

\paragraph{Problem and adversaries.}
Let $D$ be a table of $n$ records over a typed schema. The goal is a generator whose parameters and samples satisfy $(\varepsilon,\delta)$-DP with respect to $D$, whose samples are valid with high probability, and whose output is faithful and useful for downstream learning. The schema (names, types, domains) is a public input. The guarantee below holds for a public domain (Section~\ref{sec:dp_guarantee} states the assumptions). The primary adversary sees only the released synthetic table and may attempt singling out, linkage, and membership inference. As a reference we also test a stronger adversary with access to the trained model (Section~\ref{sec:model_access}); the pipeline does not release such access.

\section{Generation module}
\label{sec:method}

\subsection{Overview and configuration}
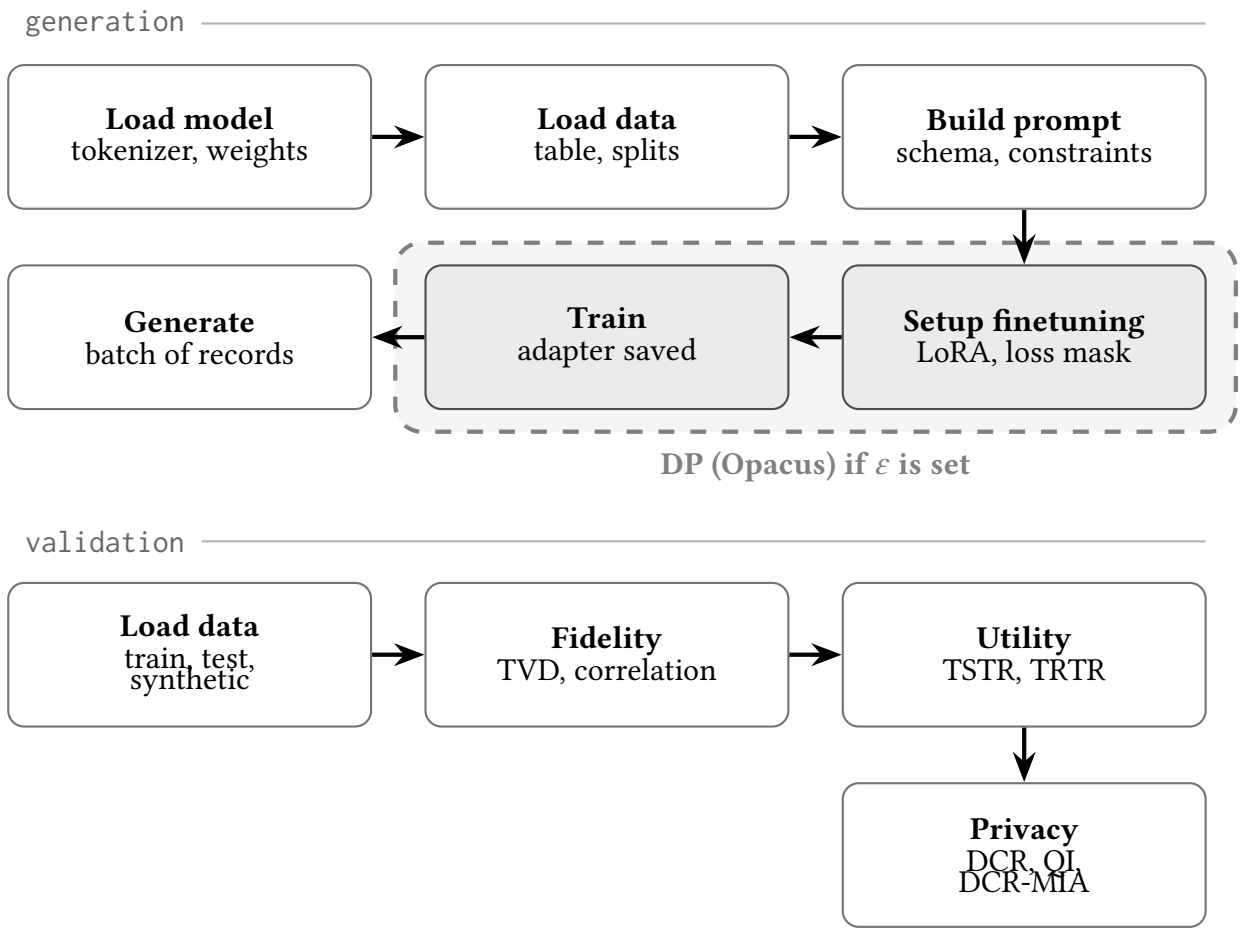
\begin{figure}
\centering
\begin{adjustbox}{max width=\columnwidth}
\begin{tikzpicture}[
  box/.style={rectangle,rounded corners=3pt,draw=black!55,minimum width=24mm,minimum height=9.5mm,align=center,font=\scriptsize,fill=white,inner sep=2pt},
  highlight/.style={box,fill=black!8,draw=black!70},
  arr/.style={-{Stealth[length=2mm]},thick},
  lbl/.style={font=\scriptsize,text=gray},
  mod/.style={font=\scriptsize\ttfamily,text=black!60,anchor=west}
]
\def\dx{27.6mm}
\node[mod] (gl) at (-12mm,7.5mm) {generation};
\draw[gray!60,thin] (gl.east) -- (67.2mm,7.5mm);
\def\ra{0mm}\def\rb{-13.25mm}\def\rd{-34.25mm}\def\re{-47.5mm}
\node[draw=gray,dashed,thick,rounded corners=5pt,rectangle,fill=black!4,minimum width=55.6mm,minimum height=12.5mm,label={[font=\scriptsize\bfseries,text=gray]below:DP (Opacus) if $\varepsilon$ is set}] (wrap) at (1.5*\dx,\rb) {};
\node[box] (model) at (0*\dx,\ra) {\textbf{Load model}\\[-1pt]tokenizer, weights};
\node[box] (data) at (1*\dx,\ra) {\textbf{Load data}\\[-1pt]table, splits};
\node[box] (prompt) at (2*\dx,\ra) {\textbf{Build prompt}\\[-1pt]schema, constraints};
\node[highlight] (ft) at (2*\dx,\rb) {\textbf{Setup finetuning}\\[-1pt]LoRA, loss mask};
\node[highlight] (train) at (1*\dx,\rb) {\textbf{Train}\\[-1pt]adapter saved};
\node[box] (gen) at (0*\dx,\rb) {\textbf{Generate}\\[-1pt]batch of records};
\draw[arr] (model) -- (data);
\draw[arr] (data) -- (prompt);
\draw[arr] (prompt) -- (ft);
\draw[arr] (ft) -- (train);
\draw[arr] (train) -- (gen);
\node[mod] (vl) at (-12mm,-26.75mm) {validation};
\draw[gray!60,thin] (vl.east) -- (67.2mm,-26.75mm);
\node[box] (vdata) at (0*\dx,\rd) {\textbf{Load data}\\[-1pt]train, test,\\[-3pt]synthetic};
\node[box] (fid) at (1*\dx,\rd) {\textbf{Fidelity}\\[-1pt]TVD, correlation};
\node[box] (util) at (2*\dx,\rd) {\textbf{Utility}\\[-1pt]TSTR, TRTR};
\node[box] (priv) at (2*\dx,\re) {\textbf{Privacy}\\[-1pt]DCR, QI,\\[-3pt]DCR-MIA};
\draw[arr] (vdata) -- (fid);
\draw[arr] (fid) -- (util);
\draw[arr] (util) -- (priv);
\end{tikzpicture}
\end{adjustbox}
\caption{Pipeline stages of the generation module (top) and the validation module (bottom).}
\label{fig:pipeline}
\Description{Flow diagram with two parts, each read in a snake order of three blocks per row. The generation part runs left to right from model loading and data loading to prompt construction, then right to left from fine-tuning setup through training to generation of records. A dashed frame groups fine-tuning setup and training. The validation part runs left to right from data loading through fidelity to utility, and continues down to privacy.}
\end{figure}

SAGE consists of two modules that run in sequence: generation, described in this section, and validation (Section~\ref{sec:validation}). A run of the generation module executes the stages in the top part of Figure~\ref{fig:pipeline} from a single configuration file, which is validated before any stage runs. The data stage loads the table under the declared schema: columns outside the schema are dropped and values are coerced to the declared type. A numeric value that cannot be parsed and, for strings, the textual encodings of missing values (\texttt{nan}, \texttt{none}, \texttt{null}, \texttt{na}, \texttt{n/a}, empty, in any case) all become null, and a null in a non-nullable column stops the run instead of being imputed. Splits are read from the dataset or carved by fractions with a fixed seed and stored, so all stages and the validation module use the same data. The dashed frame of Figure~\ref{fig:pipeline} marks the fine-tuning stages, which run with DP-SGD through Opacus when a target $\varepsilon$ is set and without DP otherwise; they are skipped with zero epochs (zero-shot ICL) and when a stored adapter exists, which is then reused. Only these stages learn from the private table, and the adapter they produce is what the $(\varepsilon,\delta)$ guarantee covers (Section~\ref{sec:dp_guarantee}). The last stage, generation, samples records in batches and checks each sample against the schema and the synthetic duplicate filter, replacing the ones that fail until the requested number of valid records is reached (Section~\ref{sec:generation}).

The configuration file has a fixed set of keys and no hidden defaults: every key is required and unknown keys are rejected, so the file fully describes the run. Appendix~\ref{app:implementation} documents the keys, the quantities derived at run time, run identity and reuse, the hardware, and the single-file output; the 180 configurations of the example deployment are in \texttt{supplementary/configs/}.

\subsection{Typed schema}
\label{sec:schema}
Each column has a type (\texttt{int}, \texttt{float}, \texttt{str}), a range specification, a nullable flag, and a flag that marks the target column. The type and the range together select one of six field kinds (Table~\ref{tab:fields}). For \texttt{int} and \texttt{float}, a range \texttt{[lo,hi]} bounds the value, \texttt{null} leaves it unbounded, and \texttt{[]} infers the bounds from the training table. For \texttt{str}, a categorical field carries its set of categories in the schema, \texttt{[]} infers the category set from the training table, and \texttt{null} declares free text. Inference from the training table is allowed only without DP and is rejected at setup when $\varepsilon$ is set (Section~\ref{sec:dp_guarantee}). The nullable flag is independent of the kind and applies to all six. Categorical fields are strings, not integer codes, so that the model can use the meaning of the names; when the domain has at most ten categories (configurable) the prompt lists them, which turns the domain constraint into a copy task. Numeric bounds belong to the schema and are enforced at generation. Free text and unbounded numbers are supported for identifiers, comments, and heavy-tailed measurements that no finite range describes. Missing values follow one rule for the three types. A nullable field accepts a null, written as JSON \texttt{null} in the record, besides a value of its type; the bounds check of \texttt{int} and \texttt{float} fields and the category check of \texttt{str} fields skip it. A non-nullable field rejects a null and, for strings, an empty or blank value; at most one field is the target, which is never nullable and is the label used by the utility metrics. An integer is accepted where a float is declared.

\begin{table}
\centering
\footnotesize
\caption{Field kinds and the schema entries that select them.}
\label{tab:fields}
\begin{tabular}{lll}
\toprule
Kind & \texttt{type} & \texttt{range} \\
\midrule
Int, bounded & \texttt{int} & \texttt{[lo,hi]} or \texttt{[]} \\
Int, unbounded & \texttt{int} & \texttt{null} \\
Float, bounded & \texttt{float} & \texttt{[lo,hi]} or \texttt{[]} \\
Float, unbounded & \texttt{float} & \texttt{null} \\
Categorical (bounded) & \texttt{str} & \texttt{["a","b",\dots]} or \texttt{[]} \\
Free text (unbounded) & \texttt{str} & \texttt{null} \\
\bottomrule
\end{tabular}
\end{table}

\subsection{Serialization and prompting}
\label{sec:prompt}
A record is a JSON object with the column names as keys, placed in the assistant turn of the native chat template between an opening fence \texttt{\textasciigrave\textasciigrave\textasciigrave json} and a closing fence \texttt{\textasciigrave\textasciigrave\textasciigrave}. The prompt contains a system message that demands JSON-only output, a user message that asks for one record, a SCHEMA table with type, nullable flag, range, and short category lists, and a CONSTRAINTS list (valid JSON, numeric bounds, listed categories). The full prompt is shown in Appendix~\ref{app:prompt}. The prompt up to the opening fence is masked from the loss. Since the schema is in the context, the model learns only the conditional distribution of values, the part that carries information about the data. The maximum sequence length is the token length of a worst-case record (the longest value of each string field in the table, the widest bound of each numeric field) plus a safety margin, so that records within the declared bounds are not truncated; unbounded numeric fields add no length and need a larger margin.

\subsection{Training}
\label{sec:lora}
The adapter is trained by supervised fine-tuning: each training record is one example, with the prompt as input and the record as JSON as target. The base weights stay frozen in the precision of the checkpoint. LoRA adapters of configurable rank $r$, scaling $\alpha$, and dropout attach to the query, key, value, and output projections (the target modules are configurable) and are kept in fp32. The loss is the cross entropy on completion tokens only, that is, the record and the closing fence (Section~\ref{sec:prompt} masks the prompt), averaged over the tokens of a sequence and then over the sequences. Padding tokens are masked too, and so is the end-of-turn token of a model whose padding token is that token. Without DP, a batch whose loss is not finite is skipped (the whole accumulation group); with DP the run aborts, to preserve the privacy guarantee. No batch was skipped in our runs.

The optimizer is AdamW~\cite{loshchilov2019decoupled} with configurable weight decay. The logical batch $B$ follows from the configured sampling rate $q$, so an epoch has about $1/q$ steps regardless of table size, and the learning rate $\eta$ is scaled from a base rate $\eta_0$ and a reference batch size $B_{\mathrm{ref}}$ (Appendix~\ref{app:derived}). Without DP, the batch is built by gradient accumulation: the table is read in micro-batches of a configurable physical size $b$, and the gradients of $\lceil B/b\rceil$ consecutive micro-batches are accumulated before each update (Section~\ref{sec:generation} states the resulting loss). At the end of each epoch the incomplete micro-batch is dropped, together with any group of micro-batches too short to make an update, so an epoch has slightly fewer steps than with DP. No clipping is applied, and gradient checkpointing reduces the memory used.

\subsection{Differentially private training}
\label{sec:dp}
With a target $\varepsilon$, training uses DP-SGD~\cite{abadi2016deep} through Opacus~\cite{yousefpour2021opacus}: Poisson sampling with rate $q$ (the inverse of the number of batches per epoch, equal to the configured value up to rounding), per-sample gradients on the adapter obtained with hooks, clipping to a norm $C$, and Gaussian noise of standard deviation $\sigma C$. The noise multiplier $\sigma$ is not chosen by hand: given $\varepsilon$, $\delta=1/(cn)$, $q$, and the number of steps $T$, a bisection search finds the $\sigma$ for which the R\'enyi accountant~\cite{mironov2017renyi} reaches the target $\varepsilon$ from below (grid of orders and tolerance in Appendix~\ref{app:derived}). After training, the achieved $\varepsilon$ is computed and recorded, and the run aborts if it exceeds the target. In the private branch the physical batch is set independently of the logical one and the update is applied once per logical batch, so the accounting depends only on $(q,\sigma,T)$ and not on the hardware. 

\subsection{Generation and acceptance rate}
\label{sec:generation}
After training, candidate records, called \emph{samples}, are generated in batches from the same prompt, which ends at the opening fence of the record, at a configurable temperature with nucleus sampling~\cite{holtzman2020curious} at a configurable top-$p$, until the closing fence or a token limit. Each sample is parsed and checked: it must be valid JSON with exactly the schema keys and types (in a non-nullable field, no null and, for strings, no empty or blank value), numeric values must lie inside the bounds, categorical values inside the domain, and, when the synthetic duplicate filter is on, the record must not repeat an earlier synthetic record. Failing samples are discarded and replaced; each is saved with the first check it failed, in the order unparsable JSON, wrong schema or types, repeated synthetic record, numeric value out of range, and category out of domain. A record that does not reach the closing fence within the token limit is cut off and fails to parse. A sample that passes all checks is a \emph{valid record}. Checkpoints are written periodically.

The \emph{acceptance rate}, the fraction of samples that pass all checks, sets the cost of generation and indicates whether the model learned the format under DP noise. The following design choices target it:\\
(i) \textbf{Schema in the context.} Types, bounds, and short category lists are visible at every training and generation step, so they are not learned from noisy gradients.\\
(ii) \textbf{Native chat format with fenced JSON.} The end of a record is unambiguous and the stop condition is cheap.\\
(iii) \textbf{Completion-only loss.} The limited signal-to-noise budget of DP-SGD is spent on the record.\\
(iv) \textbf{Truncated sampling.} Nucleus sampling cuts the tail of improbable tokens, which lowers the chance of malformed values.\\
(v) \textbf{Length budget.} The sequence length derived from the worst-case record keeps training sequences from being cut before the closing fence, so the model always sees the end of a record.\\
(vi) \textbf{Schema checks with rejection.} Invalid samples are replaced, so a residual error rate costs generation time but not the validity of the released table.

\paragraph{Optional components and memory.}
Conditional generation writes leading fields into the assistant turn and the model completes the rest, which supports class balancing and what-if tables. Extra constraints are added to the generation prompt only. An optional switch activates the synthetic duplicate filter described above. The zero-shot ICL mode skips training and prompts the base model with the schema alone, without example records; a positive \texttt{few\_shot} adds that many training records as examples (few-shot ICL), which reads $D$ and is rejected when $\varepsilon$ is set. Two parameters set the memory demand (Table~\ref{tab:params}, Appendix~\ref{app:implementation}): the physical batch size in training and the inference batch size. They trade GPU memory for duration: smaller values reduce the memory demand and larger values use the available memory to run faster. The weights of the model stay on one GPU whatever their values, so they set a minimum of memory that these parameters do not lower. Without DP, the update accumulated over $\lceil B/b\rceil$ micro-batches has the loss of a single batch of $\lceil B/b\rceil b$ examples ($B$ when $b$ divides $B$, at most $b-1$ more otherwise), because the micro-batch losses are averaged. In inference, each record is an independent sample from the same distribution, up to floating-point rounding, whatever the batch size. Runs with different values are not bit-identical, because the order of operations and the use of the random stream differ, but they optimize the same objective and sample from the same distribution.

\subsection{Differential privacy guarantee}
\label{sec:dp_guarantee}
\begin{proposition}
Let the configuration, including the schema with its bounds and category sets, be fixed independently of $D$. The adapter $\theta$ produced by the private branch of SAGE is $(\varepsilon,\delta)$-DP with respect to adding or removing one record of $D$. Any sample generated from $\theta$, and any function of such samples that does not read $D$ (including validity filtering and removal of repeated synthetic records), satisfies the same guarantee.
\end{proposition}
The first statement follows from the analysis of the subsampled Gaussian mechanism~\cite{abadi2016deep,mironov2019sampled} composed over the steps with R\'enyi DP~\cite{mironov2017renyi}, with $C$ bounding the sensitivity; the second from closure under post-processing.

\paragraph{Which options are covered.}
The guarantee depends on where an option acts. The DP parameters (target $\varepsilon$, the factor of $\delta$, the clipping norm, the sampling rate, and the epochs) calibrate the noise and fix the number of steps, and the accountant accounts for all of them. The model, the LoRA parameters, the learning rate, the weight decay, the prompt, and the schema change only what the adapter can learn; they leave the guarantee unchanged. The sampling parameters (temperature, top-$p$, repetition penalty, token limit, number of records, seed), the reasoning mode, the extra constraints, the conditional generation with fixed or ranged values, and the removal of repeated synthetic records read only the adapter or its samples and are post-processing. The two batch sizes affect memory and duration and leave the accounting unchanged, because with DP the logical batch is fixed by the sampling rate. With the settings of Table~\ref{tab:params} (Appendix~\ref{app:implementation}), no option reads $D$ after training, so the guarantee covers all of them. Options that would read $D$ outside the mechanism (ranges or categories inferred from the table with \texttt{range: []}, the filter against copies of training records, conditional values drawn from training records, and few-shot examples copied into the prompt) are rejected at setup when $\varepsilon$ is set. The one exception is the autocompletion of records from a real prefix, which is not rejected: the guarantee then covers only the generated fields, and only if the prefix fields are public.

\paragraph{Public schema.}
The proposition assumes a public schema. The numeric bounds (for example a public regulatory limit), the category sets, and the unbounded fields are declared in the schema independently of $D$. The quantities computed from the table before training, the number of records $n$ and the maximum sequence length, are likewise treated as public inputs and are not part of the accounting.

\section{Validation module}
\label{sec:validation}

The validation module takes the real training table, the real held-out table (the test split of the configuration), and the synthetic table, runs after generation without additional configuration (bottom of Figure~\ref{fig:pipeline}), and uses only data, never the model, as a custodian would before releasing a table. Because it reads the private table, its metrics are not covered by the $(\varepsilon,\delta)$ guarantee: they serve the custodian, and only the valid records are released. Its metrics are grouped as fidelity, privacy, and utility, and are computed by the stages of the bottom part of the figure. Section~\ref{sec:results} and Appendix~\ref{app:results} add a fourth group, reliability, which is defined below but does not belong to the module: it depends on the generation module and is read from the counts of drawn and discarded samples saved in the synthetic file. Free-text fields are left out of the fidelity, utility, and privacy metrics. Without a held-out table (\texttt{test\_fraction} equal to 0), the DCR-MIA and utility metrics are not computed, and the utility metrics also need a target field.

\subsection{Reliability}
The acceptance rate is $100\cdot N_{\mathrm{valid}}/N_{\mathrm{drawn}}$, with $N_{\mathrm{drawn}}$ counting all samples drawn. It lies between 0 and 100, higher is better, and 100 means that no sample was discarded; a sample counts as discarded if it fails a schema check or, with the synthetic duplicate filter on, if it repeats an earlier synthetic record. With this filter on, as in all our runs, the rate therefore measures conformity to the declared schema together with the absence of repeated synthetic records.

\subsection{Fidelity}
For each column we compute the total variation distance (TVD) between the training table and the synthetic table: over categories (nulls as a category) or over 50 equal-width bins on the union of the two ranges for numeric columns (nulls ignored). The total TVD is the unweighted mean over all columns. For numeric pairs we compare Pearson correlation matrices of the two tables and report the maximum absolute difference, the sum of the absolute differences, and the pair that attains the maximum. These cover one-dimensional marginals and linear pairwise dependence. The TVD lies between 0 and 1, where 0 means that the two distributions coincide and 1 that they do not overlap; the maximum correlation error lies between 0 and 2, since each coefficient lies between $-1$ and $1$, and the sum of the errors has no upper bound. For all of them lower is better and 0 is a perfect match; the correlation errors are undefined with fewer than two numeric columns.

\subsection{Privacy}
The privacy group measures the leakage of the released table with attacks that need no access to the model, and it complements the DP guarantee with an empirical measurement.
\paragraph{Distance to closest record and quasi-identifiers.}
Records are embedded by one-hot encoding of categorical columns and standard scaling fitted on the real training table, and distances are Euclidean. The DCR ratio is the mean distance from a synthetic record to its nearest training record divided by the mean distance from a training record to its nearest other training record: below 1, synthetic records lie closer to the training table than training records lie to each other; above 1, farther. It is nonnegative with no upper bound and has no best value: a generator that samples the distribution of the training table gives a ratio near 1, and values well below 1 can come from copying or from records concentrated in the dense regions of the table. The DCR ratio is a descriptive statistic and does not track the success of membership inference attacks~\cite{yao2025dcr}; we report it because it is simple and used in practice~\cite{ganev2023inadequacy}, and read it together with the attack below. Rows with nulls are dropped in the DCR, quasi-identifier, and attack computations. For quasi-identifiers we use the READI toolkit.\footnote{READI toolkit (IBM): \url{https://github.com/IBM/READI}.} Its column classifier flags the categorical columns whose values match a direct identifier type (such as SSN, email, phone, or address) in at least 10\% of the rows, and these columns are excluded. A brute-force search with pruning then enumerates the minimal subsets of the remaining categorical columns in which at least one group of records with identical values has fewer than $k=5$ members. We count these subsets in the training table and in the synthetic table and compare the two counts: a higher count means more column combinations that isolate small groups of records, and the count of the training table is the reference for that of the synthetic table.

\paragraph{DCR membership inference attack.}
We use a distance-based attack because it fits the release setting: it needs only the synthetic table, with no access to the model or its weights, no shadow generator, and no auxiliary data beyond the real tables used to score it. The attacker holds only the synthetic table $S$ and scores a candidate $x$ by $s(x)=-\min_{y\in S}\lVert\phi(x)-\phi(y)\rVert$, with $\phi$ the embedding above. Members are training records and non-members are held-out records, balanced to the size of the smaller group by a random subsample with a fixed seed. We report the DCR-MIA AUC, the accuracy at the threshold maximizing Youden's index~\cite{youden1950index}, and the true-positive rate at false-positive rates of 0.1\% and 1\%. The module also stores the attack restricted to the numeric columns and to the categorical columns; these two variants are not reported here. A DCR-MIA AUC of 0.5 means the synthetic table does not help this attack to tell members from non-members; a value near 1 means that members lie systematically closer to the synthetic table than non-members, and a value near 0 that they lie farther. The accuracy of a random guess is 0.5, since members and non-members are balanced; the true-positive rates are percentages, which a random guess brings to 0.1\% and 1\% at the two false-positive rates. Accuracy and true-positive rates are higher the more membership the attack reveals.

\subsection{Utility}
Under train-on-synthetic, test-on-real (TSTR)~\cite{esteban2017real}, compared with train-on-real, test-on-real (TRTR), we train a decision tree and a random forest (both of depth 28), a linear model (logistic or ridge), and an MLP, each with 10 seeds and without tuning (scikit-learn defaults apart from the depth: 100 trees, an MLP with one hidden layer of 100 units, and at most 1000 iterations for the logistic model, 500 for ridge, and 500 for the MLP, which stops early on a 10\% validation split when the training set is large enough for it), and score on the real held-out table with macro-F1 for a string target and $R^2$ for a numeric one. Features are min-max scaled (numeric) and encoded (categorical), fitted on the real training table: the tree and the forest use ordinal encoding (a category unseen in training gets a new code) and unclipped scaling, while the linear model and the MLP use one-hot encoding (unseen categories ignored) and scaling clipped to $[0,1]$. A numeric target is standardized with the mean and standard deviation of the real training table; rows with a missing target, and, for classification, held-out or synthetic rows whose label does not occur in the training table, are dropped. A missing categorical feature value is encoded as its own category. Each score is a macro-F1 between 0 and 1 or an $R^2$ of at most 1 (negative when the model is worse than predicting the mean). Utility is computed per run as $100\cdot\mathrm{TSTR}/\mathrm{TRTR}$ on the mean scores of the four families, and then averaged over runs. A value of 100 means that models trained on the synthetic table score as well as models trained on the real one; above 100, they score higher; for scores and utility alike, higher is better.

\section{Example deployment: setup}
\label{sec:setup}

We run SAGE on nine models, four datasets, and four DP levels plus a run without DP, and two baselines without DP. The values below are the settings of this deployment; each is a configuration entry.

\subsection{Models and datasets}
\paragraph{Models.}
Qwen2.5-0.5B-Instruct and Qwen2.5-7B-Instruct~\cite{qwen2025}, Qwen3.5-2B and Qwen3.5-9B,\footnote{Qwen3.5-9B model card (Qwen Team, Hugging Face): \url{https://huggingface.co/Qwen/Qwen3.5-9B}.} granite-3.3-2b-instruct and granite-3.3-8b-instruct,\footnote{granite-3.3-8b-instruct model card (IBM, Hugging Face): \url{https://huggingface.co/ibm-granite/granite-3.3-8b-instruct}.} granite-4.2-3b and granite-4.2-8b,\footnote{Granite 4.2 blog post (IBM Research): \url{https://research.ibm.com/blog/introducing-granite-4-2}.} and gpt-oss-20b~\cite{openai2025gptoss}. The last one is an LLM, much larger than the others, and is the only model with reasoning on, since its reasoning cannot be disabled; for the others it is disabled. It is included as a control to test whether an LLM with reasoning on improves on the SLMs.

\paragraph{Baselines.}
CTGAN~\cite{xu2019modeling} and GReaT~\cite{borisov2023language} are run without DP, on the same datasets with seeds 0, 1, and 2. Apart from the values below, they use the default settings of their original implementations (for GReaT, those of its PyPI package). CTGAN is a network trained from scratch, for 300 epochs with batch size 500 and learning rate $2\times10^{-4}$. GReaT fine-tunes all the weights of Qwen3-0.3B-distil for 5 epochs with batch size 32 and learning rate $5\times10^{-5}$, and samples with temperature 0.7. Their samples go through the same validity checks and validation as those of SAGE.

\paragraph{Datasets.}
Four public tables with a categorical target (train/test records, numeric and categorical columns including the target: adult 26,048/16,281, 6 and 9; buddy 12,053/3,767, 4 and 6; cardio 44,800/14,000, 5 and 7; credit 22,500/7,500, 14 and 10): adult (census income~\cite{kohavi1996scaling}),\footnote{Adult dataset (UCI Machine Learning Repository): \url{https://doi.org/10.24432/C5XW20}.} buddy (pet adoption),\footnote{Pet adoption dataset (HackerEarth): \url{https://www.hackerearth.com/problem/machine-learning/pet-adoption-9-5838c75b}.} cardio (cardiovascular disease),\footnote{Cardiovascular disease dataset (Kaggle): \url{https://www.kaggle.com/datasets/sulianova/cardiovascular-disease-dataset}.} and credit (credit default~\cite{yeh2009comparisons}). Every table mixes numeric and categorical columns, has no free-text field, and has a known range (minimum and maximum) for each numeric column. Adult is the only table with missing values: three categorical columns (workclass, occupation, native-country) are declared nullable and hold nulls in 1.8\% to 5.7\% of the training rows; the other tables have none. Adult, cardio, and credit hold demographic, health, or financial information; buddy is the smallest table and is not privacy-sensitive (its columns are anonymized in the version we use).

\paragraph{Why public tables.}
The experiments use public tables on purpose. The validation module compares the synthetic table with real records, including held-out ones, which are available only for public tables, and public tables let every result be reproduced and checked. The pipeline is not tied to them: it takes any table that fits the typed schema, and the guarantee of Section~\ref{sec:dp_guarantee} depends on the schema being public, not on the data. Adult, cardio, and credit are of the kind of data that motivates the pipeline, and no sensitive table is released in these experiments; how far the numbers transfer to another table is not established here (Section~\ref{sec:limitations}).

\subsection{Configuration}
\label{sec:config}
The configuration file has a fixed set of required keys and no hidden defaults; Appendix~\ref{app:implementation} gives the full reference and the quantities derived at run time. Apart from the model, the dataset and its schema, the DP level, the two memory parameters, and \texttt{thinking}, the same values are used in all 180 configurations; the seed is 0, 1, and 2 in the three runs. Training uses 5 epochs, $q=0.02$, base learning rate $10^{-4}$ (reference batch 64), clipping norm $C=1$, and LoRA rank 16, $\alpha=32$, on the query, key, value, and output projections; generation uses temperature 1.0, top-$p$ 0.85, and at most 1024 new tokens. The optional federated, few-shot, extra-constraint, conditional-generation, and autocompletion settings are unused. In this example deployment the hyperparameters, the ranges, and the category lists were set by inspecting the public tables; for a sensitive table they are fixed beforehand, as the guarantee of Section~\ref{sec:dp_guarantee} assumes.

\subsection{Protocol}
Each model and dataset is run without DP and with $\varepsilon\in\{10,5,3,1\}$, $\delta=1/(10n)$. The calibrated noise multiplier lies in $[0.58,0.61]$, $[0.75,0.78]$, $[0.91,0.95]$, and $[1.58,1.71]$ for the four levels across datasets, and the achieved $\varepsilon$ never exceeds the target (Appendix Table~\ref{tab:app_dp} gives them for each dataset). All other parameters are those of Table~\ref{tab:params} (Appendix~\ref{app:implementation}); with a sampling rate of 0.02, the five epochs correspond to about 250 steps. As many records are generated as there are training records. The synthetic duplicate filter is on (Table~\ref{tab:params}, Appendix~\ref{app:implementation}); as post-processing of the samples, it leaves the $(\varepsilon,\delta)$ guarantee of the DP runs unchanged (Section~\ref{sec:dp_guarantee}), and the evaluated tables contain no repeated synthetic record. Appendix Tables~\ref{tab:app_reliability} to~\ref{tab:app_reliability_end} give, for each configuration, the number of discarded repeated synthetic records (Synth. dup.) and the number of samples identical to a training record (Train dup.), which are not removed and remain in the evaluated tables; this number is computed for evaluation only and is not part of the released data. CTGAN and GReaT, which have no DP guarantee, are generated with the synthetic duplicate filter on. A zero-shot ICL control (no training, no example records) is discussed in Section~\ref{sec:results} and is not tabulated. All runs used a single NVIDIA A100 80 GB GPU with the configurations in the \texttt{supplementary/configs/} folder of the repository; the run times of Appendix Tables~\ref{tab:app_reliability} to~\ref{tab:app_reliability_end} refer to them, are the wall-clock time from the start of the process to the end of generation (model loading, training, and generation, not validation), and depend on the GPU. A configuration is a combination of model, dataset, and DP level, and reported numbers are means of its three runs (one per seed); Appendix~\ref{app:results} gives the mean and standard deviation over the three runs for every configuration. Software: Python; PyTorch~\cite{paszke2019pytorch}, Transformers~\cite{wolf2020transformers}, PEFT,\footnote{PEFT library (Hugging Face): \url{https://github.com/huggingface/peft}.} Opacus~\cite{yousefpour2021opacus}, and Datasets for training and generation; NumPy, pandas, scikit-learn~\cite{pedregosa2011scikit}, and READI for the validation module; Matplotlib and seaborn for the figures. The repository pins the version of every dependency.

\section{Results}
\label{sec:results}

Results follow four metric groups: reliability, which comes from the generation module, and fidelity, privacy, and utility, which come from the validation module. Table~\ref{tab:results_summary} reports the acceptance rate (Accept.), the samples identical to a training record (Train dup.) and the discarded repeated synthetic samples (Synth. dup.), the last two as a percentage of the $n$ records of the synthetic table (reliability), the total TVD (TVD total) and the maximum correlation error (Corr. max) (fidelity), the DCR ratio, the DCR-MIA AUC, and its true-positive rate at 1\% false-positive rate (TPR@1\%FPR) (privacy), and the utility (Util.). Each row group averages over the other factors: 36 configurations per DP level, 45 per dataset, and 20 per model. The cells are unweighted means over the configurations of the group, followed by the standard deviation of the mean over the three runs, computed from the per-configuration deviations as $\sqrt{\sum_i\sigma_i^2}/N$ under independence of the configurations. The rows of CTGAN and GReaT, the baselines of Section~\ref{sec:setup}, are computed in the same way, as the mean over their four configurations (one per dataset). Utility is not capped: 7 of the 180 configurations exceed 100 (up to 102.05). Figures~\ref{fig:tvd}, \ref{fig:dcr}, \ref{fig:auc}, and~\ref{fig:utility} show each metric by dataset, model, and DP level (no DP, then $\varepsilon=10,5,3,1$), with a vertical axis, shared by the four panels, that does not start at zero. Appendix~\ref{app:results} lists every configuration for all four groups, with further metrics. Section~\ref{sec:model_access} reports additional tests that assume access to the model.

\begin{table*}
\centering
\footnotesize
\caption{Results by DP level, dataset, and model. CTGAN and GReaT are baselines. Dup. columns are percentages of the $n$ records generated.}
\label{tab:results_summary}
\begin{adjustbox}{max width=\textwidth,center}
\begin{tabular}{lrrrrrrrrr}
\toprule
Group & \shortstack[r]{Accept. \%\\\rng{[0,100] $\uparrow$}} & \shortstack[r]{Train dup. \%\\\rng{[0,100] $\downarrow$}} & \shortstack[r]{Synth. dup. \%\\\rng{[0,100] $\downarrow$}} & \shortstack[r]{TVD total\\\rng{[0,1] $\downarrow$}} & \shortstack[r]{Corr. max\\\rng{[0,1] $\downarrow$}} & \shortstack[r]{DCR ratio\\\rng{$[0,\infty)$}} & \shortstack[r]{DCR-MIA AUC\\\rng{[0,1] $\to$ 0.5}} & \shortstack[r]{TPR@1\%FPR \%\\\rng{[0,100] $\to$ 1}} & \shortstack[r]{Util. \%\\\rng{$[0,\infty] \uparrow$}} \\
\midrule
CTGAN & \cp{69.66}{$\pm$4.69} & \cg{\textbf{0.000}}{$\pm$0.000} & \cg{\textbf{0.000}}{$\pm$0.000} & \cw{0.120}{$\pm$0.006} & \cg{0.267}{$\pm$0.023} & 2.772{$\pm$0.121} & \cg{0.502}{$\pm$0.001} & \cg{1.119}{$\pm$0.088} & \cw{89.6}{$\pm$1.74} \\
GReaT & \cg{\textbf{99.67}}{$\pm$0.07} & \cg{0.093}{$\pm$0.027} & \cg{0.148}{$\pm$0.056} & \cg{\textbf{0.082}}{$\pm$0.004} & \cg{\textbf{0.194}}{$\pm$0.010} & 0.621{$\pm$0.022} & \cg{\textbf{0.500}}{$\pm$0.001} & \cg{\textbf{0.970}}{$\pm$0.074} & \cg{\textbf{92.9}}{$\pm$0.56} \\
\midrule
$\varepsilon=\infty$ & \cg{\textbf{99.41}}{$\pm$0.03} & \cg{0.160}{$\pm$0.006} & \cw{0.557}{$\pm$0.033} & \cg{\textbf{0.098}}{$\pm$0.002} & \cw{\textbf{0.303}}{$\pm$0.003} & 0.498{$\pm$0.006} & \cg{\textbf{0.500}}{$\pm$0.000} & \cg{0.920}{$\pm$0.008} & \cg{\textbf{96.7}}{$\pm$0.05} \\
$\varepsilon=10$ & \cg{99.07}{$\pm$0.04} & \cg{0.107}{$\pm$0.005} & \cw{0.503}{$\pm$0.035} & \cw{0.125}{$\pm$0.003} & \cw{0.355}{$\pm$0.004} & 0.594{$\pm$0.009} & \cg{0.499}{$\pm$0.000} & \cg{0.948}{$\pm$0.008} & \cg{91.0}{$\pm$0.07} \\
$\varepsilon=5$ & \cg{99.17}{$\pm$0.04} & \cg{0.082}{$\pm$0.004} & \cw{0.378}{$\pm$0.025} & \cw{0.129}{$\pm$0.003} & \cw{0.363}{$\pm$0.004} & 0.683{$\pm$0.014} & \cg{0.499}{$\pm$0.000} & \cg{0.945}{$\pm$0.009} & \cw{89.1}{$\pm$0.08} \\
$\varepsilon=3$ & \cg{98.93}{$\pm$0.06} & \cg{0.079}{$\pm$0.004} & \cw{0.439}{$\pm$0.036} & \cw{0.129}{$\pm$0.003} & \cw{0.349}{$\pm$0.004} & 0.708{$\pm$0.017} & \cg{\textbf{0.500}}{$\pm$0.000} & \cg{0.963}{$\pm$0.009} & \cw{87.9}{$\pm$0.08} \\
$\varepsilon=1$ & \cg{98.72}{$\pm$0.09} & \cg{\textbf{0.045}}{$\pm$0.003} & \cg{\textbf{0.286}}{$\pm$0.023} & \cw{0.131}{$\pm$0.004} & \cw{0.378}{$\pm$0.006} & 0.861{$\pm$0.029} & \cg{\textbf{0.500}}{$\pm$0.000} & \cg{\textbf{0.972}}{$\pm$0.011} & \cw{85.8}{$\pm$0.09} \\
\midrule
adult & \cg{\textbf{99.96}}{$\pm$0.00} & \cg{\textbf{0.000}}{$\pm$0.000} & \cg{0.015}{$\pm$0.001} & \cw{0.131}{$\pm$0.002} & \cg{0.172}{$\pm$0.002} & 0.332{$\pm$0.003} & \cg{0.502}{$\pm$0.000} & \cg{1.057}{$\pm$0.005} & \cg{93.6}{$\pm$0.07} \\
buddy & \cg{98.04}{$\pm$0.09} & \cg{\textbf{0.000}}{$\pm$0.000} & \cg{\textbf{0.000}}{$\pm$0.000} & \cw{0.161}{$\pm$0.004} & \cg{\textbf{0.160}}{$\pm$0.003} & 1.290{$\pm$0.029} & \cg{0.491}{$\pm$0.000} & \cg{0.965}{$\pm$0.013} & \cw{76.8}{$\pm$0.08} \\
cardio & \cg{99.75}{$\pm$0.01} & \cg{0.062}{$\pm$0.002} & \cg{0.242}{$\pm$0.008} & \cg{\textbf{0.086}}{$\pm$0.001} & \cp{0.501}{$\pm$0.005} & 0.543{$\pm$0.004} & \cg{0.503}{$\pm$0.000} & \cg{\textbf{0.973}}{$\pm$0.005} & \cg{\textbf{97.0}}{$\pm$0.04} \\
credit & \cg{98.49}{$\pm$0.05} & \cw{0.316}{$\pm$0.007} & \cp{1.474}{$\pm$0.055} & \cg{0.112}{$\pm$0.003} & \cp{0.566}{$\pm$0.005} & 0.510{$\pm$0.006} & \cg{\textbf{0.501}}{$\pm$0.000} & \cg{0.804}{$\pm$0.006} & \cg{93.1}{$\pm$0.08} \\
\midrule
Qwen2.5-0.5B-Instruct & \cg{99.72}{$\pm$0.01} & \cg{0.055}{$\pm$0.003} & \cg{0.149}{$\pm$0.009} & \cg{0.113}{$\pm$0.003} & \cw{0.363}{$\pm$0.007} & 0.635{$\pm$0.016} & \cg{0.499}{$\pm$0.000} & \cg{0.977}{$\pm$0.013} & \cw{89.6}{$\pm$0.10} \\
Qwen2.5-7B-Instruct & \cg{99.69}{$\pm$0.02} & \cg{\textbf{0.040}}{$\pm$0.003} & \cg{\textbf{0.087}}{$\pm$0.006} & \cg{0.114}{$\pm$0.003} & \cg{0.277}{$\pm$0.005} & 0.762{$\pm$0.023} & \cg{0.499}{$\pm$0.000} & \cg{\textbf{0.990}}{$\pm$0.011} & \cw{87.8}{$\pm$0.11} \\
Qwen3.5-2B & \cg{99.37}{$\pm$0.04} & \cg{0.050}{$\pm$0.003} & \cg{0.124}{$\pm$0.008} & \cg{0.113}{$\pm$0.004} & \cg{\textbf{0.270}}{$\pm$0.005} & 0.607{$\pm$0.015} & \cg{0.499}{$\pm$0.000} & \cg{0.939}{$\pm$0.011} & \cg{\textbf{92.6}}{$\pm$0.08} \\
Qwen3.5-9B & \cg{99.78}{$\pm$0.01} & \cg{0.057}{$\pm$0.004} & \cg{0.142}{$\pm$0.010} & \cg{\textbf{0.111}}{$\pm$0.003} & \cw{0.337}{$\pm$0.005} & 0.703{$\pm$0.020} & \cg{\textbf{0.500}}{$\pm$0.000} & \cg{0.968}{$\pm$0.011} & \cg{90.0}{$\pm$0.10} \\
granite-3.3-2b-instruct & \cg{99.55}{$\pm$0.03} & \cg{0.055}{$\pm$0.003} & \cg{0.160}{$\pm$0.011} & \cw{0.121}{$\pm$0.004} & \cw{0.354}{$\pm$0.005} & 0.687{$\pm$0.031} & \cg{\textbf{0.500}}{$\pm$0.000} & \cg{0.948}{$\pm$0.011} & \cg{91.7}{$\pm$0.08} \\
granite-3.3-8b-instruct & \cg{\textbf{99.83}}{$\pm$0.01} & \cg{0.053}{$\pm$0.004} & \cg{0.131}{$\pm$0.008} & \cg{0.119}{$\pm$0.003} & \cw{0.359}{$\pm$0.007} & 0.623{$\pm$0.015} & \cg{0.499}{$\pm$0.000} & \cg{0.964}{$\pm$0.012} & \cg{91.3}{$\pm$0.09} \\
granite-4.2-3b & \cg{96.67}{$\pm$0.19} & \cg{0.158}{$\pm$0.007} & \cw{0.925}{$\pm$0.053} & \cw{0.151}{$\pm$0.008} & \cw{0.394}{$\pm$0.008} & 0.800{$\pm$0.041} & \cg{\textbf{0.500}}{$\pm$0.000} & \cg{0.888}{$\pm$0.013} & \cg{91.4}{$\pm$0.10} \\
granite-4.2-8b & \cg{98.65}{$\pm$0.06} & \cg{0.134}{$\pm$0.007} & \cw{0.649}{$\pm$0.034} & \cw{0.123}{$\pm$0.004} & \cw{0.391}{$\pm$0.006} & 0.657{$\pm$0.018} & \cg{\textbf{0.500}}{$\pm$0.000} & \cg{0.977}{$\pm$0.012} & \cw{86.1}{$\pm$0.11} \\
gpt-oss-20b & \cg{98.28}{$\pm$0.10} & \cg{0.250}{$\pm$0.011} & \cp{1.528}{$\pm$0.105} & \cw{0.138}{$\pm$0.005} & \cw{0.402}{$\pm$0.006} & 0.545{$\pm$0.011} & \cg{0.498}{$\pm$0.000} & \cg{0.897}{$\pm$0.012} & \cg{90.4}{$\pm$0.10} \\
\bottomrule
\end{tabular}
\end{adjustbox}
\end{table*}

\subsection{Reliability}
Table~\ref{tab:results_summary} shows a high acceptance rate at every DP level: 99.1\% of samples are accepted over all 180 configurations, 98.7\% at $\varepsilon=1$ against 99.4\% without DP. On average, DP noise therefore costs less than one percentage point of acceptance, but the cost is concentrated on buddy (99.8\% without DP, 96.4\% at $\varepsilon=1$, with no repeated synthetic record among its discards): on adult and cardio it is below 0.1 points, and on credit acceptance does not fall. Repeated synthetic records account for 61\% of all discarded samples (95\% on cardio and credit, none on buddy); without them the mean acceptance would be 99.9\% without DP and 99.0\% at $\varepsilon=1$. By model, acceptance at $\varepsilon=1$ ranges from 94.55\% (granite-4.2-3b) to 99.86\% (granite-3.3-8b-instruct), and the worst configuration, granite-4.2-3b on buddy at $\varepsilon=1$, reaches 82.2\% (Appendix Tables~\ref{tab:app_reliability} to~\ref{tab:app_reliability_end}). By dataset, adult reaches 99.96\% and the lowest average is 98.0\% for buddy (Table~\ref{tab:results_summary}).

\paragraph{Effect of training.}
To isolate what training adds, we ran the same prompt and generation loop on the base models without training (zero-shot ICL). The base models do not know the tables or their distributions, and most generation attempts fail the schema checks. The zero-shot ICL runs were configured for every model and dataset. We stopped a run after 10,000 consecutive failed samples and took the base model as unable to generate valid records. Only nine runs generated all the requested records without reaching it: Qwen2.5-7B-Instruct, Qwen3.5-9B, granite-3.3-2b-instruct, and granite-4.2-3b on adult; Qwen2.5-0.5B-Instruct, Qwen3.5-2B, and Qwen3.5-9B on cardio; and Qwen2.5-7B-Instruct and Qwen3.5-9B on credit. The other combinations reached the threshold and are excluded; the control is described here and not tabulated. In each of these nine runs the acceptance rate is below the lowest acceptance rate of the trained configurations on the same dataset, and where the fidelity metrics are available the TVD is higher than in every trained configuration on the same dataset. Training is therefore needed for the validity and fidelity reported in Table~\ref{tab:results_summary}, which the prompt alone does not provide.

\subsection{Fidelity}
\begin{figure}
\centering
\includegraphics[width=\columnwidth]{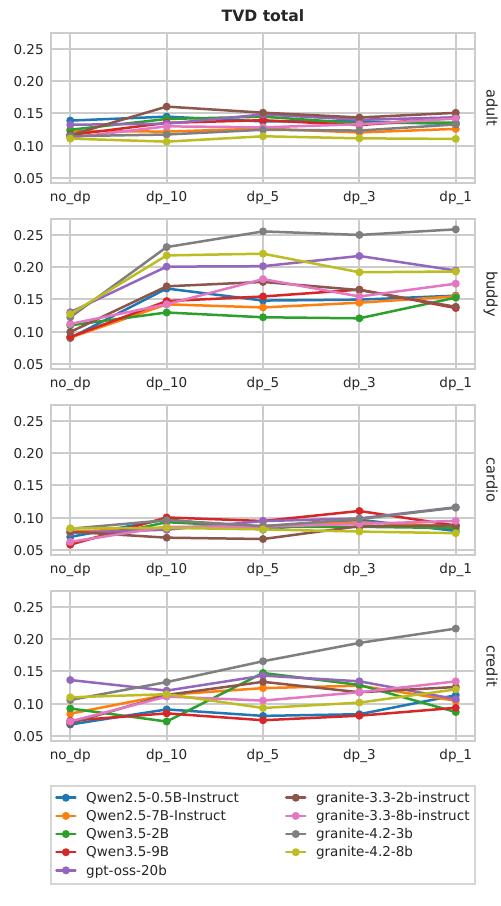}
\caption{Total TVD by dataset, model, and DP level.}
\label{fig:tvd}
\Description{Four line plots stacked in one column, one for each dataset (adult, buddy, cardio, credit, named at the right of each plot), showing the total TVD, where lower is better. Each plot has one line for each of the nine models and five points on the horizontal axis, from no DP to $\varepsilon=1$. One legend below the plots lists the models.}
\end{figure}

\paragraph{Marginals.}
The mean TVD grows from 0.098 without DP to 0.125 at $\varepsilon=10$ and stays between 0.125 and 0.131 down to $\varepsilon=1$ (Table~\ref{tab:results_summary}, Figure~\ref{fig:tvd}): on average, most of the marginal cost of DP is paid at the first step of adding noise, and tightening from 10 to 1 adds 0.006 (credit is the exception, where the TVD grows gradually from 0.091 to 0.123). Cardio has the lowest TVD (0.086) and buddy the highest (0.161); across models the values are close (0.111 to 0.123), apart from granite-4.2-3b (0.151) and gpt-oss-20b (0.138).

\paragraph{Pairwise dependence.}
The maximum correlation error of the numeric columns rises from 0.303 without DP to 0.355 at $\varepsilon=10$ and stays between 0.349 and 0.378 down to $\varepsilon=1$ (Table~\ref{tab:results_summary}). Across the four DP levels it follows no trend: only 3 of the 36 combinations of model and dataset are monotone over the five settings (no DP and the four DP levels), one increasing and two decreasing as the budget tightens. It is set mostly by the dataset, within a range of 0.07 to 0.33 on adult, 0.03 to 0.41 on buddy, 0.08 to 0.81 on cardio, and 0.36 to 0.86 on credit across all configurations, and its mean is low on buddy (0.16) and adult (0.17) and high on cardio (0.50) and credit (0.57). On cardio the error rises from 0.33 without DP to between 0.48 and 0.57 with DP, on credit it is already 0.54 without DP and reaches 0.63 at $\varepsilon=1$, while on adult and buddy it stays between 0.14 and 0.21 at every level. By model, the mean ranges from 0.27 (Qwen3.5-2B) to 0.40 (gpt-oss-20b) (Table~\ref{tab:results_summary}; Appendix Tables~\ref{tab:app_fidelity} to~\ref{tab:app_fidelity_end}).

\subsection{Privacy: tests on the released data}
\label{sec:privacy_data}
\begin{figure}
\centering
\includegraphics[width=\columnwidth]{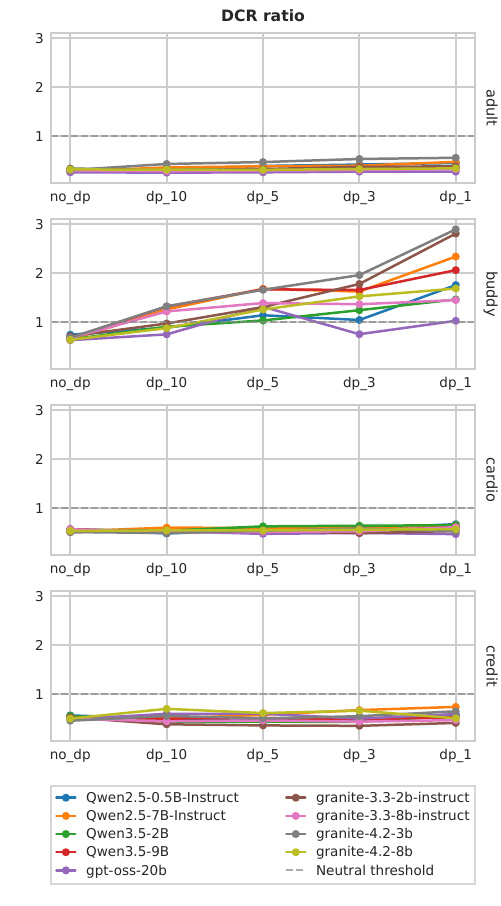}
\caption{DCR ratio by dataset, model, and DP level.}
\label{fig:dcr}
\Description{Four line plots stacked in one column, one for each dataset (adult, buddy, cardio, credit, named at the right of each plot), showing the DCR ratio, with a dashed reference line at 1. Each plot has one line for each of the nine models and five points on the horizontal axis, from no DP to $\varepsilon=1$. One legend below the plots lists the models.}
\end{figure}

\paragraph{Distance to closest record and quasi-identifiers.}
The DCR ratio increases as the budget tightens: 0.50 without DP, then 0.59, 0.68, 0.71, and 0.86 at $\varepsilon=1$ (Table~\ref{tab:results_summary}, Figure~\ref{fig:dcr}). It is below 1 in 150 of the 180 configurations, in all those on adult, cardio, and credit, and in 15 of the 45 on buddy, whose mean (1.29) rises from 0.66 without DP to 1.94 at $\varepsilon=1$ (Table~\ref{tab:results_summary}; Appendix Tables~\ref{tab:app_privacy} to~\ref{tab:app_privacy_end}). By model, the mean ranges from 0.55 (gpt-oss-20b) to 0.80 (granite-4.2-3b). Read alone, a low ratio could suggest memorization, but the attack below, which tests the same geometry, does not support it, consistent with the DCR being a poor proxy of membership risk~\cite{yao2025dcr}. Minimal quasi-identifier subsets ($k=5$) are fewer in the synthetic tables for adult (mean 11.1 against 16 in the training table) and cardio (6.3 against 14), and more for buddy (4.5 against 3) and credit (16.6 against 13).

\begin{figure}
\centering
\includegraphics[width=\columnwidth]{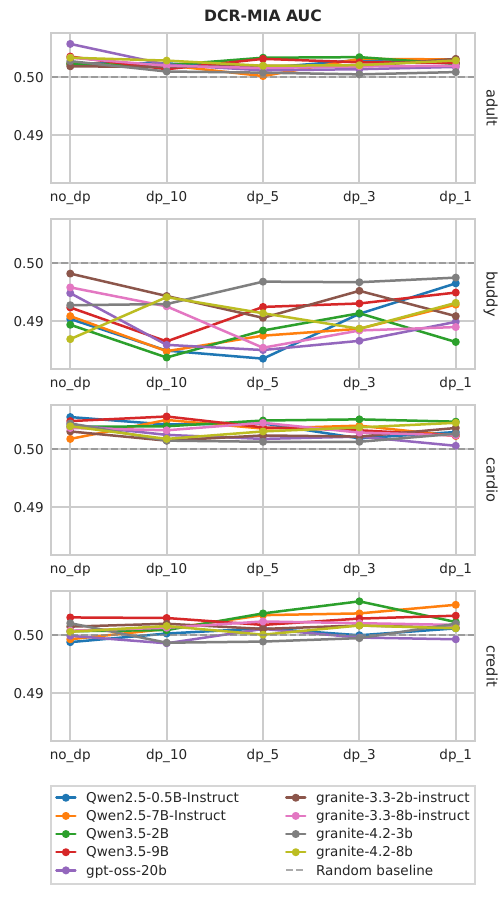}
\caption{DCR-MIA AUC by dataset, model, and DP level.}
\label{fig:auc}
\Description{Four line plots stacked in one column, one for each dataset (adult, buddy, cardio, credit, named at the right of each plot), showing the DCR-MIA AUC, with a dashed reference line at 0.5. Each plot has one line for each of the nine models and five points on the horizontal axis, from no DP to $\varepsilon=1$. One legend below the plots lists the models.}
\end{figure}

\paragraph{DCR-MIA.}
The DCR-MIA AUC is close to 0.5 at every level (Table~\ref{tab:results_summary}, Figure~\ref{fig:auc}) and lies between 0.483 and 0.506 across all 180 configurations, including those without DP; the means by dataset and by model stay between 0.491 and 0.503 (Table~\ref{tab:results_summary}). The true-positive rate at a false-positive rate of 1\%, for which chance level is 1\%, averages 0.95\% over the 180 configurations, with group means between 0.80\% and 1.06\% and a maximum of 1.51\% over single configurations (Table~\ref{tab:results_summary}; Appendix Tables~\ref{tab:app_privacy} to~\ref{tab:app_privacy_end}).

\subsection{Privacy: tests with access to the model}
\label{sec:model_access}
The metrics above assume the setting of the pipeline, in which only the synthetic table is released. We add two tests for an adversary that the pipeline does not face, one that can query the trained model. They are outside the threat model, and we do not claim that they measure what a release exposes. We use the loss attack as a reference: it measures a membership signal in the model, before the post-processing that produces the table, and shows whether the DCR-MIA on the table is able to see the effect of DP. The loss attack is the membership inference attack of Yeom et al.~\cite{yeom2018privacy}, which declares a record a member when the loss of the model on it is low. We score 1000 training records (members) and 1000 held-out records (non-members) by the negative mean cross entropy over the completion tokens and report the AUC, which covers every threshold. An AUC of 0.5 means that the loss does not separate members from non-members, and a value above 0.5 that members have the lower loss. The verbatim completion test follows the definition of extractable memorization of Carlini et al.~\cite{carlini2023quantifying}: the model receives a prefix of a real record, after the generation prompt, and completes it with greedy decoding. The prefix is the first half of the tokens of the serialized record, so that the model must complete the other half, instead of a prefix of fixed length. A completion is exact when every field equals the original (floating point values within $10^{-5}$, in absolute or relative terms). We compare the rate of exact completions on 1000 training records and on 1000 held-out records, from which records that duplicate a training record are removed; the difference between the two rates (the gap) is the memorization signal, and the held-out rate measures how predictable the records are without having been seen in fine-tuning. Table~\ref{tab:model_access} reports the loss AUC, the percentages of training and held-out records completed exactly (Verb. train, Verb. held-out), and their gap in points, averaged as in Table~\ref{tab:results_summary}; the gap is a difference of means and has no deviation.

\paragraph{Verbatim completion.}
The completion rates of training and held-out records move together: over the 180 trained configurations the Pearson correlation is 0.999 (0.86 to 0.99 within each dataset), and the gap is small, 0.8 points on average and at most 3.9, on cardio. The absolute rate is set by the table and not by the run: about 32\% on cardio, 10\% on adult, and below 1\% on buddy and credit. DP training does not drive it either: from $\varepsilon=1$ to no DP the rate of training records rises by 1.9 points and that of held-out records by 1.6, so the gap moves from 0.7 to 1.0 points. A small positive gap appears at every level, including $\varepsilon=1$.

\paragraph{Loss attack.}
Without DP the mean AUC is 0.518, and it falls to 0.501, 0.500, 0.499, and 0.497 for $\varepsilon=10$ to $1$ (Table~\ref{tab:model_access}); the highest values (0.574 and 0.582) are granite-4.2 on buddy, the smallest table. Comparing each configuration with the same model and dataset at the other levels shows the trend: the AUC without DP is above that of every DP level in 35 of 36 pairs, and above those at $\varepsilon=10$ and $\varepsilon=1$ by more than twice the combined deviation of the two configurations in 32 and 31 pairs. The DCR-MIA, on the same pairs, does not show it: without DP it is above every DP level in 12 of 36 pairs, and above $\varepsilon=1$ by more than twice the deviation in 3. Table~\ref{tab:paired} gives the fall from no DP to $\varepsilon=1$ by dataset, which is largest on buddy and smallest on cardio. Most of the fall comes at the first level of noise (0.017 of 0.020), and from $\varepsilon=10$ to $\varepsilon=1$ it goes on, by less (0.003, lower in 31 of 36 pairs). Under DP the AUC settles at a level that depends on the dataset (cardio 0.514--0.516, adult 0.503--0.505, buddy 0.486--0.493, credit 0.486--0.489) and its mean by dataset varies by less than 0.008 from $\varepsilon=10$ to $\varepsilon=1$, so we read the AUC as a difference between levels of the same configuration, not as a distance from 0.5. Two consequences follow. The DCR-MIA near 0.5 on the table does not show absence of leakage; the bound on it comes from the DP guarantee. And the loss trend is consistent with that guarantee, as a check and not as an audit, since a small AUC does not bound $\varepsilon$. The attack needs the model, which is not released, so it does not measure the released table (Appendix Tables~\ref{tab:app_model_access} to~\ref{tab:app_model_access_end}).

\begin{table}
\centering
\footnotesize
\caption{Model-access checks by DP level, dataset, and model. Verbatim rates are in \%, the gap in points.}
\label{tab:model_access}
\begin{adjustbox}{max width=\columnwidth,center}
\begin{tabular}{lrrrr}
\toprule
Group & Loss AUC & Verb. train & Verb. held-out & Gap \\
\midrule
$\varepsilon=\infty$ & $0.518 {\pm} 0.000$ & $11.9 {\pm} 0.11$ & $11.0 {\pm} 0.11$ & 1.0 \\
$\varepsilon=10$ & $0.501 {\pm} 0.000$ & $10.9 {\pm} 0.13$ & $10.1 {\pm} 0.11$ & 0.8 \\
$\varepsilon=5$ & $0.500 {\pm} 0.000$ & $11.0 {\pm} 0.13$ & $10.2 {\pm} 0.12$ & 0.8 \\
$\varepsilon=3$ & $0.499 {\pm} 0.000$ & $10.6 {\pm} 0.13$ & $9.8 {\pm} 0.12$ & 0.8 \\
$\varepsilon=1$ & $0.497 {\pm} 0.000$ & $10.1 {\pm} 0.15$ & $9.3 {\pm} 0.14$ & 0.7 \\
\midrule
adult & $0.506 {\pm} 0.000$ & $9.8 {\pm} 0.06$ & $8.9 {\pm} 0.06$ & 0.9 \\
buddy & $0.500 {\pm} 0.001$ & $0.7 {\pm} 0.02$ & $0.7 {\pm} 0.02$ & $-$0.1 \\
cardio & $0.516 {\pm} 0.000$ & $32.4 {\pm} 0.22$ & $30.1 {\pm} 0.21$ & 2.3 \\
credit & $0.490 {\pm} 0.000$ & $0.8 {\pm} 0.02$ & $0.6 {\pm} 0.01$ & 0.2 \\
\midrule
Qwen2.5-0.5B-Instruct & $0.500 {\pm} 0.001$ & $9.2 {\pm} 0.15$ & $8.5 {\pm} 0.14$ & 0.8 \\
Qwen2.5-7B-Instruct & $0.500 {\pm} 0.000$ & $9.9 {\pm} 0.14$ & $9.3 {\pm} 0.13$ & 0.7 \\
Qwen3.5-2B & $0.500 {\pm} 0.000$ & $9.2 {\pm} 0.16$ & $8.7 {\pm} 0.14$ & 0.6 \\
Qwen3.5-9B & $0.501 {\pm} 0.000$ & $9.5 {\pm} 0.13$ & $8.5 {\pm} 0.12$ & 1.1 \\
granite-3.3-2b-instruct & $0.504 {\pm} 0.000$ & $10.7 {\pm} 0.17$ & $9.4 {\pm} 0.16$ & 1.2 \\
granite-3.3-8b-instruct & $0.503 {\pm} 0.001$ & $10.2 {\pm} 0.12$ & $9.4 {\pm} 0.12$ & 0.8 \\
granite-4.2-3b & $0.507 {\pm} 0.001$ & $12.8 {\pm} 0.22$ & $12.0 {\pm} 0.22$ & 0.8 \\
granite-4.2-8b & $0.509 {\pm} 0.000$ & $12.8 {\pm} 0.22$ & $12.2 {\pm} 0.22$ & 0.7 \\
gpt-oss-20b & $0.502 {\pm} 0.000$ & $13.6 {\pm} 0.21$ & $12.8 {\pm} 0.19$ & 0.8 \\
\bottomrule
\end{tabular}
\end{adjustbox}
\end{table}

\begin{table}
\centering
\footnotesize
\caption{Fall of the AUC from no DP to $\varepsilon=1$ for the same model and dataset (mean over the models of each dataset, 9 pairs per dataset), and number of pairs in which the AUC without DP is higher. Pair counts and falls are computed from the unrounded results, so counts made on the rounded values of the appendix tables can differ by a pair.}
\label{tab:paired}
\begin{tabular}{lrrrr}
\toprule
 & \multicolumn{2}{c}{Loss attack} & \multicolumn{2}{c}{DCR-MIA} \\ \cmidrule(lr){2-3}\cmidrule(lr){4-5}
Dataset & Fall & Pairs & Fall & Pairs \\
\midrule
adult & 0.011 & 9/9 & 0.001 & 5/9 \\
buddy & 0.050 & 9/9 & 0.000 & 4/9 \\
cardio & 0.005 & 8/9 & 0.001 & 5/9 \\
credit & 0.016 & 9/9 & $-$0.001 & 3/9 \\
\midrule
All & 0.020 & 35/36 & 0.0002 & 17/36 \\
\bottomrule
\end{tabular}
\end{table}

\subsection{Utility}
\label{sec:utility}
\begin{figure}
\centering
\includegraphics[width=\columnwidth]{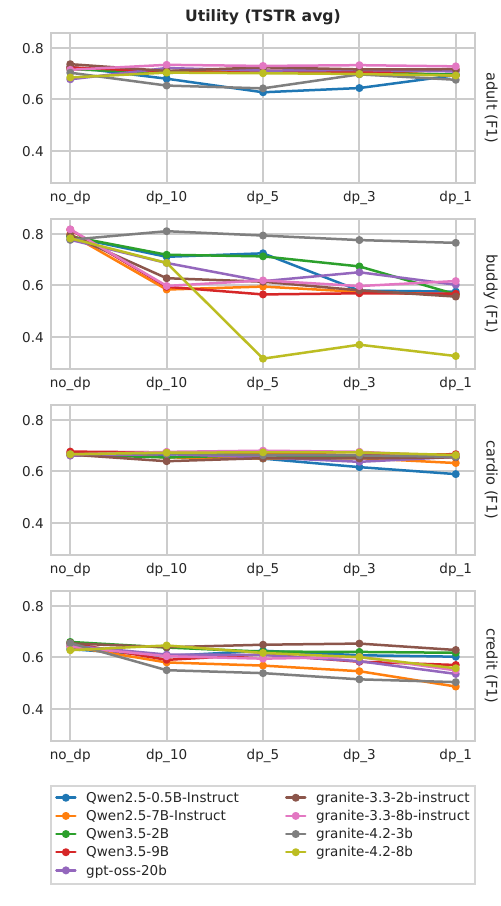}
\caption{Mean TSTR score (macro-F1) by dataset, model, and DP level.}
\label{fig:utility}
\Description{Four line plots stacked in one column, one for each dataset (adult, buddy, cardio, credit, named at the right of each plot), showing the mean TSTR score (macro-F1), where higher is better. Each plot has one line for each of the nine models and five points on the horizontal axis, from no DP to $\varepsilon=1$. One legend below the plots lists the models.}
\end{figure}

Without DP, models trained on synthetic data reach 96.7\% of the score of models trained on real data (Table~\ref{tab:results_summary}, Figure~\ref{fig:utility}). The mean utility decreases with the budget: 91.0\% at $\varepsilon=10$, 89.1\% at $\varepsilon=5$, 87.9\% at $\varepsilon=3$, and 85.8\% at $\varepsilon=1$. The trend is carried by two tables: at $\varepsilon=1$ utility is below the value without DP in 33 of 36 model-dataset pairs, only 7 pairs are monotone over the five settings, and the fall is 1.2 points on adult and 2.8 on cardio, against 13.1 on credit and 26.3 on buddy. Cardio retains 97.0\% on average and adult 93.6\%, while buddy, the smallest table, retains 76.8\%: its utility is 93.8\% without DP and 67.5\% at $\varepsilon=1$, the largest drop (Table~\ref{tab:results_summary}; Appendix Tables~\ref{tab:app_utility} to~\ref{tab:app_utility_end}).

\subsection{Comparison with baselines}
We compare SAGE with CTGAN and GReaT (Table~\ref{tab:results_summary}, Appendix~\ref{app:results}). A baseline is similar to SAGE on a dataset when its value lies within the range of the nine models without DP, and above or below it otherwise.

\paragraph{Reliability.}
CTGAN accepts 69.7\% of its samples, against 99.4\% for SAGE without DP, with 32.3\% on adult and 48.4\% on credit (SAGE: 99.99\% and 98.1\%). Its discarded samples are all due to numerical values out of range, and none repeats an earlier synthetic record. CTGAN and GReaT learn the domain from the data alone and take no ranges or category lists (the prompt of GReaT is only the beginning of a row), while SAGE declares them in its prompt. GReaT accepts 99.7\%, close to SAGE, and most of its discards on cardio and credit are repeated synthetic records (62 of 67 and 101 of 107).

\paragraph{Fidelity and privacy.}
The total TVD of CTGAN (0.120, against 0.098 for SAGE) is above that of SAGE on buddy and cardio and similar on adult and credit; that of GReaT (0.082) is below on adult and buddy and similar on cardio and credit. The maximum correlation error is lower for the baselines on average (0.267 for CTGAN and 0.194 for GReaT, against 0.303). The DCR-MIA AUC is close to 0.5 for both baselines (0.502 and 0.500), as for SAGE at every DP level, so this attack does not separate generators with and without DP.

\paragraph{Utility.}
Without DP, each of the nine models is above CTGAN (89.6\% on average) on every dataset and above GReaT (92.9\%) on adult and buddy; on cardio and credit GReaT is similar. With DP, SAGE at $\varepsilon=1$ stays above both baselines on adult (93.5\%; at least 90.0\% for every model), while its mean is below that of GReaT on the other three.

\paragraph{Scope of the comparison.}
Both baselines run without DP, so the comparison is between pipelines as deployed, not at a matched privacy budget. The established private alternatives are the marginal-based methods of Section~\ref{sec:related} (PrivBayes, MST, AIM), which are strong on low-dimensional categorical tables; a head-to-head comparison at matched $\varepsilon$ would separate the benefit of the language-model approach from that of the pipeline and is left for future work. Because only SAGE receives ranges and category lists, the comparison measures the pipeline as a whole, not the generative model alone.

\subsection{Model size and run time}
Model size has little systematic effect on quality (Table~\ref{tab:results_summary}) but a large one on run time (Appendix Tables~\ref{tab:app_reliability} to~\ref{tab:app_reliability_end}). The 0.5 billion parameter Qwen2.5 model reaches 99.72\% acceptance and 89.6\% utility, comparable to the 7 billion parameter model of the same family (99.69\% and 87.8\%), in about one seventh of the run time (25 against 183 minutes on average), and the best utility (92.6\%) belongs to a 2 billion parameter model. gpt-oss-20b, the only LLM, does not improve on the SLMs: its acceptance (98.3\%) and TVD (0.138) are worse than the average of the others, although 91\% of its discarded samples are repeated synthetic records and without them its acceptance would be 99.7\%; its utility (90.4\%) is on par, while its mean run time (325 minutes) is about twice that of the other models (167 minutes) and below that of Qwen3.5-9B (400 minutes). For a given model and dataset, DP adds 3\% to 14\% to the run time, 8\% on average. The cost is per release, not per query: once trained, an adapter can generate any number of records, and the smallest model is competitive (Qwen2.5-0.5B, 25 minutes). For tables whose statistics are captured by low-dimensional marginals, marginal-based private methods are faster and often more accurate.

\section{Limitations}
\label{sec:limitations}

\paragraph{Scope of the guarantee.}
The guarantee covers the private adapter and samples from it, under the assumptions of Section~\ref{sec:dp_guarantee}. It concerns the data used in fine-tuning and not the pre-training data of the base models. The reported $\varepsilon$ is an upper bound computed by the R\'enyi accountant.

\paragraph{Empirical evidence.}
The attacks on the released table give evidence of absence of leakage only for the attacks that were run, and the DCR-MIA does not see the effect of DP, which the loss attack, outside the threat model, does (Section~\ref{sec:model_access}); the DP guarantee is what bounds any adversary, and the pipeline reports both.

\paragraph{Design choices.}
The design choices of Section~\ref{sec:generation} are evaluated together and not one by one: the acceptance rate measures their result, and the zero-shot control isolates only the effect of training. The training recipe (LoRA rank, sampling rate, learning rate, epochs) is also fixed across all models and datasets, so the model comparison of Section~\ref{sec:results} holds under one recipe, which per-model tuning could change.

\paragraph{Evaluation scope.}
All results come from four public tables of 12,053 to 44,800 training records (Section~\ref{sec:setup}); the metrics reported here are not claimed to transfer to other tables, and a custodian can obtain them on a table of their own with the pipeline. As the tables are public, they may be part of the pre-training data of the base models, and the utility and fidelity reported may partly reflect their prior knowledge; the zero-shot control shows that the prompt alone does not suffice, but does not exclude this effect.

\paragraph{Baselines.}
Since only SAGE takes ranges and category lists (Section~\ref{sec:results}), the comparison with the baselines measures the pipeline as a whole and not the generative model alone. Without DP, the mean run time of SAGE ranges from 24 to 378 minutes across the nine models, against 1.1 for CTGAN and 9.4 for GReaT (Appendix Table~\ref{tab:app_reliability}). The cost is per release, not per query: the adapter serves any number of records, the smallest model is competitive (Qwen2.5-0.5B, 25 minutes), and DP adds at most 14\%. Section~\ref{sec:results} discusses when marginal-based private methods are faster and more accurate.

\paragraph{Validation with custodians.}
The benefit to custodians is argued from the design and from the measurements of Section~\ref{sec:results}; we did not validate it with custodians (no interviews or deployment).

\paragraph{Future work.}
An attack on the released table that detects the effect of DP, as the loss attack does on the model, is left for future work, as is the private estimation of the bounds and category sets, which the guarantee of Section~\ref{sec:dp_guarantee} assumes public.

\section{Conclusion}
\label{sec:conclusion}

We presented SAGE, a configurable pipeline that turns small language models into tabular data synthesizers with optional differential privacy. It combines a typed schema, structured serialization in the chat format of the model, LoRA adaptation, DP-SGD with a R\'enyi accountant, a generation loop designed to keep acceptance high, and a validation module that includes a membership inference attack. Over 180 configurations, 98.7\% of samples were accepted at $\varepsilon=1$, attacks stayed close to random guessing (the DCR-MIA AUC lies between 0.48 and 0.51, and the loss attack, which needs model access, has a mean AUC of 0.52 without DP and 0.50 with it), and utility was 85.8\% of the real-data score at $\varepsilon=1$ (96.7\% without DP). The LLM with reasoning that we tested gave no benefit. Two batch size parameters, which do not enter the DP accounting, scale the memory demand of a run, so that a configuration can be adapted to a smaller GPU if the weights of the model fit in it, at the price of a longer run time (we ran on one GPU type only).

\bibliographystyle{ACM-Reference-Format}
\bibliography{refs}

\appendix
\section{Prompt}
\label{app:prompt}

Figure~\ref{fig:prompt} shows the prompt that the pipeline builds once per run, for a schema of three fields, as it is passed through the native chat template of the model; Section~\ref{sec:prompt} describes its parts.

\begin{figure}
\begin{lstlisting}[belowskip=0pt]
[system]
You are a synthetic data generator API. Output only a valid JSON object.
No thinking, no reasoning, no explanation, no text before or after.
Any output outside the JSON block is a failure.

[user]
Generate exactly one synthetic record.

# SCHEMA
| Field  | Type | Nullable | Allowed values  |
|--------|------|----------|-----------------|
| age    | int  | no       | [17, 90]        |
| gender | str  | no       | female, male    |
| city   | str  | no       | (unconstrained) |

# CONSTRAINTS
- Output must be strictly valid JSON.
- Numeric fields must stay within the [min, max] range given in the SCHEMA.
- Categorical fields with a value list in the SCHEMA must use exactly one
  of those values.

[assistant]
```json
\end{lstlisting}
\begin{lstlisting}[aboveskip=0pt,belowskip=0pt,basicstyle=\scriptsize\ttfamily\color{black!45}]
{"age": 26, "gender": "male", "city": "..."}
```
\end{lstlisting}
\caption{Prompt for a schema of three fields. The gray text is generated by the model.}
\label{fig:prompt}
\Description{Plain-text listing of the system message, the user message with a SCHEMA table and a CONSTRAINTS list, and the assistant turn that opens the JSON block; the JSON record and the closing fence, generated by the model, are shown in gray.}
\end{figure}

\section{Implementation and reproducibility}
\label{app:implementation}

This appendix collects the operational details that are not needed to follow the main text: the configuration reference, the quantities derived at run time, run identity and reuse, and the hardware and output files. The 180 configuration files of the example deployment are in \texttt{supplementary/configs/} in the repository. The optional features marked as unused below do not enter any reported run.

\subsection{Configuration reference}
\label{app:config}

Table~\ref{tab:params} lists every key of the configuration file with the value used in this deployment. All of them are parameters to adapt to the use case. Apart from the model, the dataset and its schema, the DP level (\texttt{epsilon}), the two memory parameters (\texttt{max\_physical\_batch\_size} and \texttt{inference\_batch\_size}), and \texttt{thinking}, they are the same in all 180 configurations; the seed takes the values 0, 1, and 2 in the three runs of each configuration. In this example deployment the hyperparameters, the ranges, and the category lists were set by inspecting the public tables; for a sensitive table they are fixed beforehand, as the guarantee of Section~\ref{sec:dp_guarantee} assumes.

\begin{table}
\centering
\footnotesize
\caption{Configuration parameters and the values used in this paper.}
\label{tab:params}
\begin{adjustbox}{max width=\columnwidth,center}
\begin{tabular}{lll}
\toprule
Group & Key & Value used \\
\midrule
Model & \texttt{name} & base model \\
 Model & \texttt{source} & \texttt{hf} \\
\midrule
Dataset & \texttt{name} & benchmark table \\
 Dataset & \texttt{source} & \texttt{hf} \\
 Dataset & \texttt{train\_split} & train \\
 Dataset & \texttt{train\_fraction} & 1 \\
 Dataset & \texttt{test\_split} & test \\
 Dataset & \texttt{test\_fraction} & 1 \\
 Dataset & \texttt{fields} & one entry per column \\
\midrule
Prompt & \texttt{max\_categories\_to\_list} & 10 \\
 Prompt & \texttt{seq\_len\_safety\_margin} & 16 \\
 Prompt & \texttt{system} & fixed text \\
 Prompt & \texttt{user} & fixed text \\
 Prompt & \texttt{constraints} & three fixed rules \\
 Prompt & \texttt{assistant\_prefix} & \texttt{"\textasciigrave\textasciigrave\textasciigrave json\textbackslash n"} \\
 Prompt & \texttt{assistant\_suffix} & \texttt{"\textbackslash n\textasciigrave\textasciigrave\textasciigrave"} \\
\midrule
Training & \texttt{epochs} & 5 (0 in zero-shot ICL) \\
 Training & \texttt{sample\_rate\_target} & 0.02 \\
 Training & \texttt{max\_physical\_batch\_size} & 2, 4, 8, 16 \\
 Training & \texttt{lr\_base} & $10^{-4}$ \\
 Training & \texttt{lr\_ref\_batch\_size} & 64 \\
 Training & \texttt{weight\_decay} & 0 \\
 Training & \texttt{max\_grad\_norm} & 1.0 \\
 Training & \texttt{lora\_r} & 16 \\
 Training & \texttt{lora\_alpha} & 32 \\
 Training & \texttt{lora\_dropout} & 0 \\
 Training & \texttt{target\_modules} & q, k, v, o projections \\
 Training & \texttt{fl} & null \\
\midrule
DP & \texttt{epsilon} & null, 10, 5, 3, 1 \\
 DP & \texttt{delta\_denominator\_factor} & 10 \\
\midrule
Generation & \texttt{seed} & 0, 1, 2 (one per run) \\
 Generation & \texttt{num\_samples} & \texttt{train} \\
 Generation & \texttt{inference\_batch\_size} & 128, 256, 512 \\
 Generation & \texttt{max\_new\_tokens} & 1024 \\
 Generation & \texttt{temperature} & 1.0 \\
 Generation & \texttt{top\_p} & 0.85 \\
 Generation & \texttt{repetition\_penalty} & 1.0 \\
 Generation & \texttt{filter\_original\_duplicates} & false \\
 Generation & \texttt{filter\_synthetic\_duplicates} & true \\
 Generation & \texttt{thinking} & false (true for gpt-oss-20b) \\
 Generation & \texttt{extra\_constraints} & null \\
 Generation & \texttt{few\_shot} & null \\
 Generation & \texttt{autofill} & null \\
 Generation & \texttt{autocompletion} & null \\
\bottomrule
\end{tabular}
\end{adjustbox}
\end{table}

\paragraph{Model and dataset.}
\texttt{name} is the Hub identifier or the local location of the model or of the dataset, and \texttt{source} says which: \texttt{hf} reads it from the Hub, and \texttt{local} reads a model directory (tokenizer and weights, without access to the Hub) or a \texttt{.json} or \texttt{.csv} file, which is loaded whole. A local file has no splits, so its test table is held out from it by setting \texttt{test\_split} to null. The model is loaded on the GPU in the precision of its checkpoint, and the custom code of its repository is allowed. The training table is the \texttt{train\_split}, of which a random subsample seeded by \texttt{seed} is kept according to \texttt{train\_fraction}. The test table is the \texttt{test\_split}, kept according to \texttt{test\_fraction}; if \texttt{test\_split} is null, the test set is taken from the train split, disjoint from the training subset, and the two fractions sum to at most 1. A \texttt{test\_fraction} of 0 disables the test set. Here every table uses its train and test splits in full. \texttt{fields} is the typed schema, with \texttt{type} (\texttt{int}, \texttt{float}, \texttt{str}), \texttt{range}, \texttt{nullable}, and \texttt{is\_target} for each column (Section~\ref{sec:schema}).

\paragraph{Prompt.}
\texttt{max\_categories\_to\_list} is the number of categories above which a categorical field is listed as unconstrained in the prompt; its values are still checked. \texttt{seq\_len\_safety\_margin} tokens are added to the estimated longest sequence. \texttt{system} and \texttt{user} are the fixed texts of the chat prompt (Appendix~\ref{app:prompt}), and \texttt{constraints} are the three fixed rules appended to the schema under the heading CONSTRAINTS. \texttt{assistant\_prefix} is the fence that opens the record, and \texttt{assistant\_suffix} the fence that closes it, which is also the stop string of generation.

\paragraph{Training.}
\texttt{epochs} is the number of passes over the training table; zero skips training (zero-shot ICL). The rate $q$ of \texttt{sample\_rate\_target} defines the logical batch, and with DP it is the Poisson sampling rate. \texttt{max\_physical\_batch\_size} is the number of training examples per forward and backward pass; it sets memory and time, and without DP it also rounds the logical batch up to a multiple of $b$. \texttt{lr\_base} is the base learning rate $\eta_0$ and \texttt{lr\_ref\_batch\_size} the reference batch size $B_{\mathrm{ref}}$, from which the learning rate is scaled with the logical batch (Table~\ref{tab:derived}). \texttt{weight\_decay} is that of AdamW, and \texttt{max\_grad\_norm} is the per-sample clipping norm $C$, used with DP only. The adapter has rank \texttt{lora\_r}, scaling \texttt{lora\_alpha}, and dropout \texttt{lora\_dropout}, and \texttt{target\_modules} are the layers that receive it. \texttt{fl} is null to train centrally; an integer $K\ge2$ simulates federated learning on one machine, with the training table split into $K$ equal shards, \texttt{epochs} as the number of rounds, and the adapters averaged weighted by shard size (FedAvg); with DP each client has its own noise multiplier and accountant, and the reported $\varepsilon$ is the maximum over the clients. It is not used here.

\paragraph{DP.}
The target $\varepsilon$ is \texttt{epsilon}, and null disables DP; the factor $c$ in $\delta=1/(cn)$ is \texttt{delta\_denominator\_factor}.

\paragraph{Generation.}
\texttt{seed} seeds Python, NumPy, PyTorch, and the subsampling of the table. \texttt{num\_samples} is the number of valid records to generate, an integer or \texttt{train} for as many as there are training records; discarded samples are regenerated. \texttt{inference\_batch\_size} is the number of records generated in parallel and affects only memory and run time. \texttt{max\_new\_tokens} is the token limit per record, and \texttt{temperature}, \texttt{top\_p} (the nucleus threshold), and \texttt{repetition\_penalty} (1.0: none) set the sampling. \texttt{filter\_original\_duplicates} is false in every run: the filter would compare samples with the training table, so its output would not be covered by the $(\varepsilon,\delta)$ guarantee (Section~\ref{sec:dp_guarantee}), and we keep it off. When \texttt{filter\_synthetic\_duplicates} is true, the pipeline discards records that repeat an earlier synthetic record. \texttt{thinking} sets the reasoning mode of the chat template. \texttt{extra\_constraints} are rules appended to the prompt at generation only, and \texttt{autofill}, the key of the conditional generation (Section~\ref{sec:generation}), writes leading fields into the assistant turn at generation only. Its keys must be the first fields of the schema, in schema order and without gaps, with at least one field left to the model, because the model learned the fields in that order and completes the rest after the written ones. Each value is fixed or drawn anew for every record: \texttt{[min, max]} gives a uniform random number in the interval for numeric fields (floats rounded to four decimals), and a list of categories a random category for string fields. Types and domains are checked before training, and the written fields go through the same validity checks as the others. \texttt{few\_shot} is the number of training records added as examples to the prompt in the \texttt{epochs}\,=\,0 mode; it requires \texttt{epochs}\,=\,0 and is rejected when DP is on because it copies training records into the prompt. \texttt{autocompletion} generates one record for each record of the training or test table: the leading fields are copied from the real record into the assistant turn and the model completes the last fields listed, which must be the last ones of the schema; it excludes \texttt{autofill}. Because the prefix is read from real records, with DP the guarantee covers only the generated fields, and only if the prefix fields are public, so the pipeline leaves this choice to the user. None of \texttt{extra\_constraints}, \texttt{few\_shot}, conditional generation, or \texttt{autocompletion} is used here.

\subsection{Derived quantities}
\label{app:derived}

Constants that are not configuration keys, such as the grid of R\'enyi orders and the settings of the validation module, are fixed in the code and described in Sections~\ref{sec:dp} and~\ref{sec:validation}. Table~\ref{tab:derived} lists the quantities that the pipeline derives from the keys and from the training table, with what each depends on. In the table, $n$ is the number of training records, and $E$, $q$, $b$, $m$, $c$, $\eta_0$, and $B_{\mathrm{ref}}$ are the values of \texttt{epochs}, \texttt{sample\_rate\_target}, \texttt{max\_physical\_batch\_size}, \texttt{seq\_len\_safety\_margin}, \texttt{delta\_denominator\_factor}, \texttt{lr\_base}, and \texttt{lr\_ref\_batch\_size}. The logical batch, the sampling rate, the learning rate, $\delta$, $\sigma$, the maximum sequence length, and the achieved $\varepsilon$ are saved with the synthetic table. Appendix Table~\ref{tab:app_dp} gives $\delta$, $B$, $q_a$, $T$, $\sigma$, and the achieved $\varepsilon$ of this deployment.

\begin{table}
\centering
\footnotesize
\caption{Quantities derived at run time and what each depends on.}
\label{tab:derived}
\begin{adjustbox}{max width=\columnwidth,center}
\begin{tabular}{lll}
\toprule
Group & Quantity & Derived from \\
\midrule
Dataset & Records to generate $N$ & \texttt{num\_samples}, $n$ \\
\midrule
Prompt & Maximum sequence length $L$ & $m$, schema, prompt, tokenizer \\
\midrule
Training & Logical batch $B$ & $q$, $n$ \\
 Training & Sampling rate $q_a$ & $B$, $n$ \\
 Training & Steps $T$ (with DP) & $E$, $q_a$ \\
 Training & Learning rate $\eta$ & $\eta_0$, $B_{\mathrm{ref}}$, $B$ \\
 Training & Accumulation steps $A$ & $b$, $B$ \\
\midrule
DP & Failure probability $\delta$ & $c$, $n$ \\
 DP & Noise multiplier $\sigma$ & \texttt{epsilon}, $\delta$, $q_a$, $T$ \\
 DP & Achieved $\varepsilon$ & $\sigma$, $\delta$, $q_a$, $T$ \\
\bottomrule
\end{tabular}
\end{adjustbox}
\end{table}

\paragraph{Derived quantities.}
The maximum sequence length is $L=\ell(\text{prompt}\,\Vert\,r^{\ast})+m$, with $\ell$ the length in tokens and $r^{\ast}$ the worst-case record: for each string field its longest value in the training table, for each numeric field its bound of largest absolute value; training sequences are padded or truncated to $L$. The logical batch is $B=\mathrm{round}(qn)$. The sampling rate $q_a=1/\lceil n/B\rceil$ is the one used by the sampler and by the accountant, while the value saved with the synthetic table is $B/n$. The learning rate is $\eta=\eta_0\log_2(1+B/B_{\mathrm{ref}})$, and with DP the number of steps is $T=E/q_a=E\lceil n/B\rceil$. Without DP, the accumulation steps are $A=\lceil B/b\rceil$, each update averages $Ab$ records, and an epoch has $\lfloor\lfloor n/b\rfloor/A\rfloor$ steps, since the incomplete micro-batch and any incomplete accumulation group at its end are dropped; with DP the update is applied once per logical batch. The failure probability $\delta=1/(cn)$ exists with DP only. The noise multiplier $\sigma$ (DP only) is found by bisection so that $\varepsilon-0.01\le\varepsilon_{\mathrm{RDP}}(\sigma,q_a,T,\delta)\le\varepsilon$, with $\varepsilon_{\mathrm{RDP}}$ the R\'enyi accountant on a fixed grid of 36 orders. The achieved $\varepsilon$ (DP only) is $\varepsilon_{\mathrm{RDP}}(\sigma,q_a,T,\delta)$ computed after training on the same grid. The 36 orders are:
\begin{quote}
\footnotesize
1.01, 1.02, 1.05, 1.1, 1.2, 1.3, 1.4, 1.5, 1.7, 2, 2.5, 3, 3.5, 4, 4.5, 5, 5.5, 6, 7, 8, 9, 10, 16, 32, 64, 128, 256, 512, 1024, 2048, 4096, 8192, 16384, 32768, 65536, 131072.
\end{quote}

\paragraph{How the keys shape a run.}
The keys act on what the adapter can learn, on the cost of the run, and on the noise that DP requires. The cost of training follows the number of updates ($T$ with DP, fewer without) and the sequence length $L$; the physical batch size $b$ trades memory for time and, without DP, changes the number and size of the updates only through the rounding above. With DP, each step spends privacy, so more epochs at the same rate mean more steps and, for the same $\varepsilon$, a larger noise multiplier $\sigma$; a larger rate $q$ raises the chance that each record enters a step and spends more privacy per step. The clipping norm $C$ scales the noise added to the summed gradient to $\sigma C$. Without DP, $\delta$, $C$, and $\sigma$ do not exist and the keys that define them are unused. In generation, \texttt{max\_new\_tokens} must exceed the length in tokens of the longest record, and \texttt{num\_samples} sets the number of valid records independently of $n$.

\subsection{Run identity, storage, and hardware}
\label{app:runs}

A run is identified by the name of its configuration file, which must read \texttt{<model>\_<dataset>}, followed by \texttt{\_dp\_<eps>} when DP is on and by \texttt{\_icl} in the zero-shot ICL runs, and which is checked against the keys it contains (the model and dataset names and \texttt{epsilon}); an optional free-text prefix ending in \texttt{+} labels variants of the same run. The generation module runs on a CUDA or Apple MPS GPU, or on CPU (practical only for very small models); with several NVIDIA GPUs and none selected by the environment, it uses the one with the most free memory. Three objects are stored: the splits, once per dataset; the adapter, once per run; and the synthetic table, once per run. Each is reused when it exists: stored splits are not rebuilt, a stored adapter skips training (the noise multiplier and the achieved $\varepsilon$ are then not recomputed), and a stored synthetic table skips generation. Because reuse is decided by file name alone, a key that changes a stored object (the split fractions or the seed, the training keys, the sampling keys) calls for a new run name or for removing the old file.

Each run writes a single JSON file with the configuration, the derived quantities listed in Section~\ref{app:derived}, the generated records, the discarded samples, and, after validation, the metrics. The elapsed time saved in the file is the wall-clock time from the start of the generation process to the end of generation (model loading, training, and generation), and does not include validation.

\section{Complete results}
\label{app:results}

Tables~\ref{tab:app_reliability} to~\ref{tab:app_utility_end} list the metrics for all 180 configurations, with CTGAN and GReaT first (not for model access), in the order reliability (from the generation), fidelity, privacy, and utility (from the validation module); the model-access checks, including those not discussed in Section~\ref{sec:results}, are in the privacy group. Every cell is the mean over three runs followed by its standard deviation. Table~\ref{tab:app_dp}, the last, is an exception: it lists the quantities derived at run time in the DP runs (Appendix~\ref{app:derived}), which depend only on the dataset and the target $\varepsilon$, so with no deviation. Model names are abbreviated: Q = Qwen, G = granite, with the number of parameters in billions (Q2.5-0.5B is Qwen2.5-0.5B-Instruct, G3.3-2B is granite-3.3-2b-instruct). In the reliability tables, every run generates as many valid records as training records, so the samples drawn are that number plus Discarded; Train dup. counts samples identical to a training record (Section~\ref{sec:setup}), Synth. dup. counts discarded samples that repeat an earlier synthetic record (a part of Discarded), (\%) columns give the same counts as a percentage of $n$, the number of records of the synthetic table, and Time is the wall-clock time of the run in minutes (Section~\ref{sec:setup}). In the fidelity tables, the worst pair is the numeric columns with the largest absolute correlation error. In the privacy tables, QI train and QI synt. count the quasi-identifiers of the training and synthetic tables; TPR@0.1 and TPR@1 are the true-positive rates (percent) at the two false-positive rates. In the utility tables, Tree, LR, RF, and MLP are the TSTR scores of the four model families, and TSTR and TRTR are their means; Util. is defined in Section~\ref{sec:validation}.

\begin{table*}
\centering
\footnotesize
\caption{Reliability for each configuration.}
\label{tab:app_reliability}
\begin{adjustbox}{max width=\textwidth,center}
\begin{tabular}{llrrrrrrrr}
\toprule
Model & Dataset & $\varepsilon$ & Discarded & Accept. (\%) & Train dup. & Train dup. (\%) & Synth. dup. & Synth. dup. (\%) & Time (min) \\ \midrule
CTGAN & adult & $\infty$ & $72290 {\pm} 51139.3$ & $32.34 {\pm} 17.69$ & $0 {\pm} 0.0$ & $0.000 {\pm} 0.000$ & $0 {\pm} 0.0$ & $0.000 {\pm} 0.000$ & $1.06 {\pm} 0.03$ \\
CTGAN & buddy & $\infty$ & $225 {\pm} 127.9$ & $98.18 {\pm} 1.03$ & $0 {\pm} 0.0$ & $0.000 {\pm} 0.000$ & $0 {\pm} 0.0$ & $0.000 {\pm} 0.000$ & $0.48 {\pm} 0.01$ \\
CTGAN & cardio & $\infty$ & $140 {\pm} 174.5$ & $99.69 {\pm} 0.39$ & $0 {\pm} 0.0$ & $0.000 {\pm} 0.000$ & $0 {\pm} 0.0$ & $0.000 {\pm} 0.000$ & $1.78 {\pm} 0.08$ \\
CTGAN & credit & $\infty$ & $24442 {\pm} 5859.0$ & $48.44 {\pm} 6.09$ & $0 {\pm} 0.0$ & $0.000 {\pm} 0.000$ & $0 {\pm} 0.0$ & $0.000 {\pm} 0.000$ & $0.88 {\pm} 0.02$ \\
GReaT & adult & $\infty$ & $159 {\pm} 42.4$ & $99.39 {\pm} 0.16$ & $1 {\pm} 1.7$ & $0.004 {\pm} 0.007$ & $1 {\pm} 1.4$ & $0.004 {\pm} 0.005$ & $9.2 {\pm} 0.1$ \\
GReaT & buddy & $\infty$ & $11 {\pm} 2.9$ & $99.91 {\pm} 0.02$ & $0 {\pm} 0.0$ & $0.000 {\pm} 0.000$ & $0 {\pm} 0.0$ & $0.000 {\pm} 0.000$ & $3.9 {\pm} 0.1$ \\
GReaT & cardio & $\infty$ & $67 {\pm} 7.6$ & $99.85 {\pm} 0.02$ & $45 {\pm} 6.6$ & $0.100 {\pm} 0.015$ & $62 {\pm} 7.5$ & $0.138 {\pm} 0.017$ & $13.1 {\pm} 0.1$ \\
\bottomrule
\end{tabular}
\end{adjustbox}
\end{table*}
\begin{table*}
\centering
\footnotesize
\caption{Reliability for each configuration (continued).}
\label{tab:app_reliability_cont}
\begin{adjustbox}{max width=\textwidth,center}
\begin{tabular}{llrrrrrrrr}
\toprule
Model & Dataset & $\varepsilon$ & Discarded & Accept. (\%) & Train dup. & Train dup. (\%) & Synth. dup. & Synth. dup. (\%) & Time (min) \\ \midrule
Q3.5-9B & adult & $\infty$ & $0 {\pm} 0.0$ & $100.00 {\pm} 0.00$ & $0 {\pm} 0.0$ & $0.000 {\pm} 0.000$ & $0 {\pm} 0.0$ & $0.000 {\pm} 0.000$ & $381.6 {\pm} 5.7$ \\
Q3.5-9B & adult & 10 & $0 {\pm} 0.0$ & $100.00 {\pm} 0.00$ & $0 {\pm} 0.0$ & $0.000 {\pm} 0.000$ & $0 {\pm} 0.0$ & $0.000 {\pm} 0.000$ & $397.8 {\pm} 7.2$ \\
Q3.5-9B & adult & 5 & $2 {\pm} 1.4$ & $99.99 {\pm} 0.01$ & $0 {\pm} 0.0$ & $0.000 {\pm} 0.000$ & $1 {\pm} 0.8$ & $0.004 {\pm} 0.003$ & $404.5 {\pm} 7.9$ \\
Q3.5-9B & adult & 3 & $4 {\pm} 2.1$ & $99.98 {\pm} 0.01$ & $0 {\pm} 0.0$ & $0.000 {\pm} 0.000$ & $0 {\pm} 0.0$ & $0.000 {\pm} 0.000$ & $419.4 {\pm} 6.7$ \\
Q3.5-9B & adult & 1 & $6 {\pm} 2.3$ & $99.98 {\pm} 0.01$ & $1 {\pm} 1.0$ & $0.004 {\pm} 0.004$ & $1 {\pm} 0.8$ & $0.004 {\pm} 0.003$ & $400.5 {\pm} 7.2$ \\
Q3.5-9B & buddy & $\infty$ & $0 {\pm} 0.0$ & $100.00 {\pm} 0.00$ & $0 {\pm} 0.0$ & $0.000 {\pm} 0.000$ & $0 {\pm} 0.0$ & $0.000 {\pm} 0.000$ & $143.9 {\pm} 2.6$ \\
Q3.5-9B & buddy & 10 & $51 {\pm} 9.2$ & $99.58 {\pm} 0.08$ & $0 {\pm} 0.0$ & $0.000 {\pm} 0.000$ & $0 {\pm} 0.0$ & $0.000 {\pm} 0.000$ & $155.9 {\pm} 2.7$ \\
\bottomrule
\end{tabular}
\end{adjustbox}
\end{table*}
\begin{table*}
\centering
\footnotesize
\caption{Reliability for each configuration (continued).}
\label{tab:app_reliability_end}
\begin{adjustbox}{max width=\textwidth,center}
\begin{tabular}{llrrrrrrrr}
\toprule
Model & Dataset & $\varepsilon$ & Discarded & Accept. (\%) & Train dup. & Train dup. (\%) & Synth. dup. & Synth. dup. (\%) & Time (min) \\ \midrule
G4.2-3B & adult & $\infty$ & $11 {\pm} 3.5$ & $99.96 {\pm} 0.01$ & $0 {\pm} 0.0$ & $0.000 {\pm} 0.000$ & $3 {\pm} 1.5$ & $0.012 {\pm} 0.006$ & $88.0 {\pm} 0.8$ \\
G4.2-3B & adult & 10 & $15 {\pm} 4.2$ & $99.94 {\pm} 0.02$ & $0 {\pm} 0.0$ & $0.000 {\pm} 0.000$ & $0 {\pm} 0.0$ & $0.000 {\pm} 0.000$ & $95.5 {\pm} 0.9$ \\
G4.2-3B & adult & 5 & $25 {\pm} 5.8$ & $99.90 {\pm} 0.02$ & $0 {\pm} 0.0$ & $0.000 {\pm} 0.000$ & $1 {\pm} 0.9$ & $0.004 {\pm} 0.003$ & $94.2 {\pm} 1.0$ \\
G4.2-3B & adult & 3 & $27 {\pm} 6.3$ & $99.90 {\pm} 0.02$ & $0 {\pm} 0.0$ & $0.000 {\pm} 0.000$ & $1 {\pm} 1.0$ & $0.004 {\pm} 0.004$ & $94.4 {\pm} 0.8$ \\
G4.2-3B & adult & 1 & $16 {\pm} 4.7$ & $99.94 {\pm} 0.02$ & $0 {\pm} 0.0$ & $0.000 {\pm} 0.000$ & $0 {\pm} 0.0$ & $0.000 {\pm} 0.000$ & $94.9 {\pm} 1.0$ \\
G4.2-3B & buddy & $\infty$ & $78 {\pm} 11.8$ & $99.36 {\pm} 0.10$ & $0 {\pm} 0.0$ & $0.000 {\pm} 0.000$ & $0 {\pm} 0.0$ & $0.000 {\pm} 0.000$ & $30.6 {\pm} 0.2$ \\
G4.2-3B & buddy & 10 & $1029 {\pm} 121.0$ & $92.13 {\pm} 0.93$ & $0 {\pm} 0.0$ & $0.000 {\pm} 0.000$ & $0 {\pm} 0.0$ & $0.000 {\pm} 0.000$ & $32.1 {\pm} 0.2$ \\
\bottomrule
\end{tabular}
\end{adjustbox}
\end{table*}

\begin{table*}
\centering
\footnotesize
\caption{Fidelity for each configuration.}
\label{tab:app_fidelity}
\begin{adjustbox}{max width=\textwidth,center}
\begin{tabular}{llrrrrl}
\toprule
Model & Dataset & $\varepsilon$ & TVD total & Corr. max & Corr. total & Worst pair \\ \midrule
CTGAN & adult & $\infty$ & $0.134 {\pm} 0.019$ & $0.110 {\pm} 0.034$ & $0.69 {\pm} 0.16$ & \texttt{education-num} $\leftrightarrow$ \texttt{capital-gain} \\
CTGAN & buddy & $\infty$ & $0.154 {\pm} 0.012$ & $0.274 {\pm} 0.016$ & $0.37 {\pm} 0.06$ & \texttt{num\_0} $\leftrightarrow$ \texttt{num\_1} \\
CTGAN & cardio & $\infty$ & $0.093 {\pm} 0.007$ & $0.258 {\pm} 0.083$ & $0.83 {\pm} 0.18$ & \texttt{weight} $\leftrightarrow$ \texttt{ap\_hi} \\
CTGAN & credit & $\infty$ & $0.099 {\pm} 0.003$ & $0.424 {\pm} 0.006$ & $9.84 {\pm} 0.38$ & \texttt{BILL\_AMT5} $\leftrightarrow$ \texttt{BILL\_AMT6} \\
GReaT & adult & $\infty$ & $0.096 {\pm} 0.006$ & $0.121 {\pm} 0.017$ & $0.55 {\pm} 0.03$ & \texttt{age} $\leftrightarrow$ \texttt{hours-per-week} \\
GReaT & buddy & $\infty$ & $0.086 {\pm} 0.008$ & $0.034 {\pm} 0.009$ & $0.09 {\pm} 0.02$ & \texttt{num\_1} $\leftrightarrow$ \texttt{num\_3} \\
GReaT & cardio & $\infty$ & $0.067 {\pm} 0.004$ & $0.244 {\pm} 0.029$ & $0.77 {\pm} 0.04$ & \texttt{weight} $\leftrightarrow$ \texttt{ap\_hi} \\
\bottomrule
\end{tabular}
\end{adjustbox}
\end{table*}
\begin{table*}
\centering
\footnotesize
\caption{Fidelity for each configuration (continued).}
\label{tab:app_fidelity_cont}
\begin{adjustbox}{max width=\textwidth,center}
\begin{tabular}{llrrrrl}
\toprule
Model & Dataset & $\varepsilon$ & TVD total & Corr. max & Corr. total & Worst pair \\ \midrule
Q3.5-9B & adult & $\infty$ & $0.117 {\pm} 0.007$ & $0.233 {\pm} 0.008$ & $0.62 {\pm} 0.03$ & \texttt{age} $\leftrightarrow$ \texttt{hours-per-week} \\
Q3.5-9B & adult & 10 & $0.135 {\pm} 0.011$ & $0.107 {\pm} 0.004$ & $0.59 {\pm} 0.03$ & \texttt{age} $\leftrightarrow$ \texttt{hours-per-week} \\
Q3.5-9B & adult & 5 & $0.139 {\pm} 0.010$ & $0.113 {\pm} 0.004$ & $0.44 {\pm} 0.03$ & \texttt{age} $\leftrightarrow$ \texttt{hours-per-week} \\
Q3.5-9B & adult & 3 & $0.132 {\pm} 0.009$ & $0.116 {\pm} 0.006$ & $0.40 {\pm} 0.02$ & \texttt{age} $\leftrightarrow$ \texttt{hours-per-week} \\
Q3.5-9B & adult & 1 & $0.144 {\pm} 0.013$ & $0.074 {\pm} 0.004$ & $0.42 {\pm} 0.03$ & \texttt{age} $\leftrightarrow$ \texttt{hours-per-week} \\
Q3.5-9B & buddy & $\infty$ & $0.092 {\pm} 0.009$ & $0.182 {\pm} 0.015$ & $0.26 {\pm} 0.02$ & \texttt{num\_0} $\leftrightarrow$ \texttt{num\_1} \\
Q3.5-9B & buddy & 10 & $0.147 {\pm} 0.017$ & $0.152 {\pm} 0.013$ & $0.28 {\pm} 0.02$ & \texttt{num\_0} $\leftrightarrow$ \texttt{num\_1} \\
\bottomrule
\end{tabular}
\end{adjustbox}
\end{table*}
\begin{table*}
\centering
\footnotesize
\caption{Fidelity for each configuration (continued).}
\label{tab:app_fidelity_end}
\begin{adjustbox}{max width=\textwidth,center}
\begin{tabular}{llrrrrl}
\toprule
Model & Dataset & $\varepsilon$ & TVD total & Corr. max & Corr. total & Worst pair \\ \midrule
G4.2-3B & adult & $\infty$ & $0.115 {\pm} 0.008$ & $0.329 {\pm} 0.022$ & $0.82 {\pm} 0.04$ & \texttt{age} $\leftrightarrow$ \texttt{hours-per-week} \\
G4.2-3B & adult & 10 & $0.117 {\pm} 0.008$ & $0.319 {\pm} 0.020$ & $0.63 {\pm} 0.04$ & \texttt{age} $\leftrightarrow$ \texttt{hours-per-week} \\
G4.2-3B & adult & 5 & $0.125 {\pm} 0.011$ & $0.317 {\pm} 0.021$ & $0.92 {\pm} 0.04$ & \texttt{age} $\leftrightarrow$ \texttt{hours-per-week} \\
G4.2-3B & adult & 3 & $0.123 {\pm} 0.010$ & $0.281 {\pm} 0.017$ & $0.75 {\pm} 0.04$ & \texttt{age} $\leftrightarrow$ \texttt{hours-per-week} \\
G4.2-3B & adult & 1 & $0.133 {\pm} 0.015$ & $0.309 {\pm} 0.027$ & $0.77 {\pm} 0.05$ & \texttt{age} $\leftrightarrow$ \texttt{hours-per-week} \\
G4.2-3B & buddy & $\infty$ & $0.122 {\pm} 0.016$ & $0.030 {\pm} 0.003$ & $0.06 {\pm} 0.00$ & \texttt{num\_1} $\leftrightarrow$ \texttt{num\_2} \\
G4.2-3B & buddy & 10 & $0.231 {\pm} 0.050$ & $0.073 {\pm} 0.008$ & $0.17 {\pm} 0.01$ & \texttt{num\_0} $\leftrightarrow$ \texttt{num\_1} \\
\bottomrule
\end{tabular}
\end{adjustbox}
\end{table*}

\begin{table*}
\centering
\footnotesize
\caption{Privacy for each configuration.}
\label{tab:app_privacy}
\begin{adjustbox}{max width=\textwidth,center}
\begin{tabular}{llrrrrrrrr}
\toprule
\multicolumn{3}{c}{} & \multicolumn{3}{c}{DCR and quasi-identifiers} & \multicolumn{4}{c}{DCR-MIA} \\ \cmidrule(lr){4-6}\cmidrule(lr){7-10}
Model & Dataset & $\varepsilon$ & DCR ratio & QI train & QI synt. & AUC & Acc. & TPR@0.1 & TPR@1 \\ \midrule
CTGAN & adult & $\infty$ & $2.021 {\pm} 0.280$ & $16 {\pm} 0.0$ & $20.7 {\pm} 0.6$ & $0.504 {\pm} 0.001$ & $0.507 {\pm} 0.001$ & $0.09 {\pm} 0.04$ & $1.16 {\pm} 0.10$ \\
CTGAN & buddy & $\infty$ & $3.767 {\pm} 0.153$ & $3 {\pm} 0.0$ & $7.0 {\pm} 0.0$ & $0.499 {\pm} 0.003$ & $0.506 {\pm} 0.001$ & $0.16 {\pm} 0.21$ & $1.11 {\pm} 0.22$ \\
CTGAN & cardio & $\infty$ & $1.332 {\pm} 0.100$ & $14 {\pm} 0.0$ & $13.0 {\pm} 1.0$ & $0.504 {\pm} 0.002$ & $0.506 {\pm} 0.001$ & $0.13 {\pm} 0.07$ & $1.12 {\pm} 0.20$ \\
CTGAN & credit & $\infty$ & $3.967 {\pm} 0.351$ & $13 {\pm} 0.0$ & $29.7 {\pm} 4.9$ & $0.502 {\pm} 0.001$ & $0.505 {\pm} 0.001$ & $0.11 {\pm} 0.08$ & $1.09 {\pm} 0.15$ \\
GReaT & adult & $\infty$ & $0.422 {\pm} 0.029$ & $16 {\pm} 0.0$ & $12.3 {\pm} 4.5$ & $0.504 {\pm} 0.000$ & $0.505 {\pm} 0.000$ & $0.13 {\pm} 0.02$ & $1.13 {\pm} 0.14$ \\
GReaT & buddy & $\infty$ & $0.870 {\pm} 0.054$ & $3 {\pm} 0.0$ & $3.7 {\pm} 0.6$ & $0.492 {\pm} 0.004$ & $0.505 {\pm} 0.001$ & $0.01 {\pm} 0.02$ & $0.90 {\pm} 0.19$ \\
\bottomrule
\end{tabular}
\end{adjustbox}
\end{table*}
\begin{table*}
\centering
\footnotesize
\caption{Privacy for each configuration (continued).}
\label{tab:app_privacy_cont}
\begin{adjustbox}{max width=\textwidth,center}
\begin{tabular}{llrrrrrrrr}
\toprule
\multicolumn{3}{c}{} & \multicolumn{3}{c}{DCR and quasi-identifiers} & \multicolumn{4}{c}{DCR-MIA} \\ \cmidrule(lr){4-6}\cmidrule(lr){7-10}
Model & Dataset & $\varepsilon$ & DCR ratio & QI train & QI synt. & AUC & Acc. & TPR@0.1 & TPR@1 \\ \midrule
Q3.5-9B & adult & $\infty$ & $0.300 {\pm} 0.011$ & $16 {\pm} 0.0$ & $17.0 {\pm} 4.4$ & $0.504 {\pm} 0.001$ & $0.507 {\pm} 0.001$ & $0.10 {\pm} 0.01$ & $1.04 {\pm} 0.02$ \\
Q3.5-9B & adult & 10 & $0.290 {\pm} 0.013$ & $16 {\pm} 0.0$ & $10.0 {\pm} 3.2$ & $0.501 {\pm} 0.001$ & $0.504 {\pm} 0.001$ & $0.12 {\pm} 0.01$ & $0.94 {\pm} 0.03$ \\
Q3.5-9B & adult & 5 & $0.276 {\pm} 0.015$ & $16 {\pm} 0.0$ & $10.0 {\pm} 3.7$ & $0.503 {\pm} 0.001$ & $0.506 {\pm} 0.001$ & $0.15 {\pm} 0.01$ & $1.08 {\pm} 0.03$ \\
Q3.5-9B & adult & 3 & $0.317 {\pm} 0.015$ & $16 {\pm} 0.0$ & $10.0 {\pm} 3.6$ & $0.503 {\pm} 0.001$ & $0.505 {\pm} 0.001$ & $0.08 {\pm} 0.01$ & $0.90 {\pm} 0.03$ \\
Q3.5-9B & adult & 1 & $0.335 {\pm} 0.027$ & $16 {\pm} 0.0$ & $13.0 {\pm} 4.1$ & $0.503 {\pm} 0.001$ & $0.504 {\pm} 0.001$ & $0.06 {\pm} 0.01$ & $0.96 {\pm} 0.03$ \\
Q3.5-9B & buddy & $\infty$ & $0.666 {\pm} 0.055$ & $3 {\pm} 0.0$ & $4.0 {\pm} 1.8$ & $0.492 {\pm} 0.002$ & $0.504 {\pm} 0.002$ & $0.08 {\pm} 0.02$ & $0.90 {\pm} 0.08$ \\
\bottomrule
\end{tabular}
\end{adjustbox}
\end{table*}
\begin{table*}
\centering
\footnotesize
\caption{Privacy for each configuration (continued).}
\label{tab:app_privacy_end}
\begin{adjustbox}{max width=\textwidth,center}
\begin{tabular}{llrrrrrrrr}
\toprule
\multicolumn{3}{c}{} & \multicolumn{3}{c}{DCR and quasi-identifiers} & \multicolumn{4}{c}{DCR-MIA} \\ \cmidrule(lr){4-6}\cmidrule(lr){7-10}
Model & Dataset & $\varepsilon$ & DCR ratio & QI train & QI synt. & AUC & Acc. & TPR@0.1 & TPR@1 \\ \midrule
G4.2-3B & adult & $\infty$ & $0.296 {\pm} 0.016$ & $16 {\pm} 0.0$ & $10.0 {\pm} 3.2$ & $0.503 {\pm} 0.001$ & $0.505 {\pm} 0.001$ & $0.10 {\pm} 0.01$ & $1.09 {\pm} 0.03$ \\
G4.2-3B & adult & 10 & $0.421 {\pm} 0.030$ & $16 {\pm} 0.0$ & $11.0 {\pm} 4.1$ & $0.501 {\pm} 0.001$ & $0.505 {\pm} 0.001$ & $0.09 {\pm} 0.01$ & $1.22 {\pm} 0.02$ \\
G4.2-3B & adult & 5 & $0.461 {\pm} 0.036$ & $16 {\pm} 0.0$ & $9.0 {\pm} 3.6$ & $0.501 {\pm} 0.001$ & $0.504 {\pm} 0.001$ & $0.09 {\pm} 0.01$ & $1.01 {\pm} 0.03$ \\
G4.2-3B & adult & 3 & $0.523 {\pm} 0.045$ & $16 {\pm} 0.0$ & $15.0 {\pm} 3.5$ & $0.501 {\pm} 0.001$ & $0.504 {\pm} 0.001$ & $0.07 {\pm} 0.01$ & $1.06 {\pm} 0.02$ \\
G4.2-3B & adult & 1 & $0.548 {\pm} 0.057$ & $16 {\pm} 0.0$ & $20.0 {\pm} 5.3$ & $0.501 {\pm} 0.001$ & $0.504 {\pm} 0.001$ & $0.09 {\pm} 0.01$ & $1.02 {\pm} 0.03$ \\
G4.2-3B & buddy & $\infty$ & $0.672 {\pm} 0.067$ & $3 {\pm} 0.0$ & $5.0 {\pm} 2.4$ & $0.493 {\pm} 0.002$ & $0.505 {\pm} 0.002$ & $0.08 {\pm} 0.02$ & $0.58 {\pm} 0.08$ \\
\bottomrule
\end{tabular}
\end{adjustbox}
\end{table*}

\begin{table*}
\centering
\footnotesize
\caption{Model-access checks for each configuration. Verbatim rates are in \%, the gap in points.}
\label{tab:app_model_access}
\begin{adjustbox}{max width=\textwidth,center}
\begin{tabular}{llrrrrr}
\toprule
Model & Dataset & $\varepsilon$ & Loss AUC & Verb. train & Verb. held-out & Gap \\ \midrule
Q2.5-0.5B & adult & $\infty$ & $0.513 {\pm} 0.001$ & $11.0 {\pm} 0.42$ & $10.0 {\pm} 0.42$ & 1.0 \\
Q2.5-0.5B & adult & 10 & $0.506 {\pm} 0.001$ & $8.0 {\pm} 0.37$ & $8.7 {\pm} 0.34$ & $-$0.7 \\
Q2.5-0.5B & adult & 5 & $0.504 {\pm} 0.001$ & $6.8 {\pm} 0.35$ & $6.3 {\pm} 0.29$ & 0.5 \\
Q2.5-0.5B & adult & 3 & $0.505 {\pm} 0.001$ & $7.1 {\pm} 0.33$ & $6.6 {\pm} 0.34$ & 0.5 \\
Q2.5-0.5B & adult & 1 & $0.503 {\pm} 0.002$ & $6.6 {\pm} 0.37$ & $5.9 {\pm} 0.36$ & 0.7 \\
Q2.5-0.5B & buddy & $\infty$ & $0.509 {\pm} 0.003$ & $0.0 {\pm} 0.00$ & $0.0 {\pm} 0.00$ & 0.0 \\
Q2.5-0.5B & buddy & 10 & $0.491 {\pm} 0.003$ & $0.0 {\pm} 0.00$ & $0.0 {\pm} 0.00$ & 0.0 \\
\bottomrule
\end{tabular}
\end{adjustbox}
\end{table*}
\begin{table*}
\centering
\footnotesize
\caption{Model-access checks for each configuration (continued).}
\label{tab:app_model_access_cont}
\begin{adjustbox}{max width=\textwidth,center}
\begin{tabular}{llrrrrr}
\toprule
Model & Dataset & $\varepsilon$ & Loss AUC & Verb. train & Verb. held-out & Gap \\ \midrule
Q3.5-9B & adult & $\infty$ & $0.515 {\pm} 0.001$ & $11.3 {\pm} 0.45$ & $10.3 {\pm} 0.41$ & 1.0 \\
Q3.5-9B & adult & 10 & $0.506 {\pm} 0.001$ & $10.7 {\pm} 0.41$ & $10.2 {\pm} 0.36$ & 0.5 \\
Q3.5-9B & adult & 5 & $0.508 {\pm} 0.001$ & $10.3 {\pm} 0.43$ & $9.2 {\pm} 0.40$ & 1.1 \\
Q3.5-9B & adult & 3 & $0.506 {\pm} 0.001$ & $9.6 {\pm} 0.43$ & $8.2 {\pm} 0.32$ & 1.4 \\
Q3.5-9B & adult & 1 & $0.505 {\pm} 0.001$ & $7.0 {\pm} 0.34$ & $6.9 {\pm} 0.36$ & 0.1 \\
Q3.5-9B & buddy & $\infty$ & $0.539 {\pm} 0.003$ & $0.0 {\pm} 0.00$ & $0.0 {\pm} 0.00$ & 0.0 \\
Q3.5-9B & buddy & 10 & $0.485 {\pm} 0.003$ & $0.0 {\pm} 0.00$ & $0.0 {\pm} 0.00$ & 0.0 \\
\bottomrule
\end{tabular}
\end{adjustbox}
\end{table*}
\begin{table*}
\centering
\footnotesize
\caption{Model-access checks for each configuration (continued).}
\label{tab:app_model_access_end}
\begin{adjustbox}{max width=\textwidth,center}
\begin{tabular}{llrrrrr}
\toprule
Model & Dataset & $\varepsilon$ & Loss AUC & Verb. train & Verb. held-out & Gap \\ \midrule
G4.2-3B & adult & $\infty$ & $0.519 {\pm} 0.001$ & $12.2 {\pm} 0.45$ & $11.2 {\pm} 0.55$ & 1.0 \\
G4.2-3B & adult & 10 & $0.503 {\pm} 0.001$ & $10.2 {\pm} 0.43$ & $8.4 {\pm} 0.41$ & 1.8 \\
G4.2-3B & adult & 5 & $0.504 {\pm} 0.001$ & $9.9 {\pm} 0.42$ & $9.8 {\pm} 0.48$ & 0.1 \\
G4.2-3B & adult & 3 & $0.502 {\pm} 0.001$ & $9.7 {\pm} 0.48$ & $8.5 {\pm} 0.39$ & 1.2 \\
G4.2-3B & adult & 1 & $0.502 {\pm} 0.001$ & $7.6 {\pm} 0.47$ & $6.8 {\pm} 0.40$ & 0.8 \\
G4.2-3B & buddy & $\infty$ & $0.574 {\pm} 0.003$ & $1.4 {\pm} 0.17$ & $1.4 {\pm} 0.17$ & 0.0 \\
G4.2-3B & buddy & 10 & $0.499 {\pm} 0.004$ & $2.7 {\pm} 0.31$ & $1.9 {\pm} 0.25$ & 0.8 \\
\bottomrule
\end{tabular}
\end{adjustbox}
\end{table*}

\begin{table*}
\centering
\footnotesize
\caption{Utility for each configuration.}
\label{tab:app_utility}
\begin{adjustbox}{max width=\textwidth,center}
\begin{tabular}{llrrrrrrrr}
\toprule
Model & Dataset & $\varepsilon$ & Tree & LR & RF & MLP & TSTR & TRTR & Util. (\%) \\ \midrule
CTGAN & adult & $\infty$ & $0.671 {\pm} 0.010$ & $0.433 {\pm} 0.000$ & $0.743 {\pm} 0.009$ & $0.730 {\pm} 0.012$ & $0.644 {\pm} 0.006$ & $0.751 {\pm} 0.000$ & $85.81 {\pm} 0.83$ \\
CTGAN & buddy & $\infty$ & $0.679 {\pm} 0.015$ & $0.673 {\pm} 0.045$ & $0.798 {\pm} 0.005$ & $0.799 {\pm} 0.006$ & $0.737 {\pm} 0.007$ & $0.846 {\pm} 0.000$ & $87.17 {\pm} 0.85$ \\
CTGAN & cardio & $\infty$ & $0.611 {\pm} 0.013$ & $0.611 {\pm} 0.030$ & $0.684 {\pm} 0.030$ & $0.639 {\pm} 0.035$ & $0.636 {\pm} 0.026$ & $0.679 {\pm} 0.000$ & $93.73 {\pm} 3.89$ \\
CTGAN & credit & $\infty$ & $0.552 {\pm} 0.014$ & $0.562 {\pm} 0.078$ & $0.609 {\pm} 0.052$ & $0.646 {\pm} 0.030$ & $0.592 {\pm} 0.036$ & $0.646 {\pm} 0.000$ & $91.61 {\pm} 5.63$ \\
GReaT & adult & $\infty$ & $0.719 {\pm} 0.002$ & $0.433 {\pm} 0.000$ & $0.771 {\pm} 0.007$ & $0.718 {\pm} 0.016$ & $0.660 {\pm} 0.006$ & $0.750 {\pm} 0.000$ & $87.98 {\pm} 0.79$ \\
GReaT & buddy & $\infty$ & $0.814 {\pm} 0.005$ & $0.494 {\pm} 0.026$ & $0.827 {\pm} 0.008$ & $0.794 {\pm} 0.001$ & $0.732 {\pm} 0.009$ & $0.846 {\pm} 0.000$ & $86.60 {\pm} 1.01$ \\
GReaT & cardio & $\infty$ & $0.652 {\pm} 0.004$ & $0.641 {\pm} 0.003$ & $0.714 {\pm} 0.006$ & $0.697 {\pm} 0.017$ & $0.676 {\pm} 0.007$ & $0.679 {\pm} 0.000$ & $99.35 {\pm} 0.68$ \\
\bottomrule
\end{tabular}
\end{adjustbox}
\end{table*}
\begin{table*}
\centering
\footnotesize
\caption{Utility for each configuration (continued).}
\label{tab:app_utility_cont}
\begin{adjustbox}{max width=\textwidth,center}
\begin{tabular}{llrrrrrrrr}
\toprule
Model & Dataset & $\varepsilon$ & Tree & LR & RF & MLP & TSTR & TRTR & Util. (\%) \\ \midrule
Q3.5-9B & adult & $\infty$ & $0.695 {\pm} 0.001$ & $0.700 {\pm} 0.001$ & $0.741 {\pm} 0.001$ & $0.760 {\pm} 0.003$ & $0.724 {\pm} 0.001$ & $0.751 {\pm} 0.003$ & $96.44 {\pm} 0.40$ \\
Q3.5-9B & adult & 10 & $0.700 {\pm} 0.002$ & $0.671 {\pm} 0.001$ & $0.728 {\pm} 0.002$ & $0.727 {\pm} 0.006$ & $0.707 {\pm} 0.002$ & $0.750 {\pm} 0.003$ & $94.17 {\pm} 0.44$ \\
Q3.5-9B & adult & 5 & $0.688 {\pm} 0.002$ & $0.672 {\pm} 0.001$ & $0.722 {\pm} 0.002$ & $0.742 {\pm} 0.005$ & $0.706 {\pm} 0.002$ & $0.751 {\pm} 0.003$ & $94.05 {\pm} 0.45$ \\
Q3.5-9B & adult & 3 & $0.695 {\pm} 0.002$ & $0.679 {\pm} 0.001$ & $0.712 {\pm} 0.002$ & $0.735 {\pm} 0.004$ & $0.705 {\pm} 0.002$ & $0.751 {\pm} 0.003$ & $93.97 {\pm} 0.44$ \\
Q3.5-9B & adult & 1 & $0.706 {\pm} 0.002$ & $0.687 {\pm} 0.002$ & $0.726 {\pm} 0.002$ & $0.731 {\pm} 0.005$ & $0.713 {\pm} 0.002$ & $0.751 {\pm} 0.003$ & $94.93 {\pm} 0.48$ \\
Q3.5-9B & buddy & $\infty$ & $0.863 {\pm} 0.003$ & $0.703 {\pm} 0.002$ & $0.869 {\pm} 0.003$ & $0.827 {\pm} 0.004$ & $0.816 {\pm} 0.002$ & $0.846 {\pm} 0.001$ & $96.42 {\pm} 0.32$ \\
Q3.5-9B & buddy & 10 & $0.647 {\pm} 0.005$ & $0.532 {\pm} 0.001$ & $0.587 {\pm} 0.003$ & $0.611 {\pm} 0.010$ & $0.594 {\pm} 0.003$ & $0.846 {\pm} 0.001$ & $70.24 {\pm} 0.35$ \\
\bottomrule
\end{tabular}
\end{adjustbox}
\end{table*}
\begin{table*}
\centering
\footnotesize
\caption{Utility for each configuration (continued).}
\label{tab:app_utility_end}
\begin{adjustbox}{max width=\textwidth,center}
\begin{tabular}{llrrrrrrrr}
\toprule
Model & Dataset & $\varepsilon$ & Tree & LR & RF & MLP & TSTR & TRTR & Util. (\%) \\ \midrule
G4.2-3B & adult & $\infty$ & $0.686 {\pm} 0.001$ & $0.673 {\pm} 0.001$ & $0.714 {\pm} 0.002$ & $0.740 {\pm} 0.004$ & $0.703 {\pm} 0.002$ & $0.751 {\pm} 0.003$ & $93.68 {\pm} 0.41$ \\
G4.2-3B & adult & 10 & $0.654 {\pm} 0.003$ & $0.636 {\pm} 0.002$ & $0.666 {\pm} 0.002$ & $0.657 {\pm} 0.012$ & $0.653 {\pm} 0.004$ & $0.751 {\pm} 0.003$ & $87.03 {\pm} 0.58$ \\
G4.2-3B & adult & 5 & $0.643 {\pm} 0.001$ & $0.631 {\pm} 0.001$ & $0.640 {\pm} 0.001$ & $0.656 {\pm} 0.010$ & $0.642 {\pm} 0.002$ & $0.750 {\pm} 0.003$ & $85.62 {\pm} 0.45$ \\
G4.2-3B & adult & 3 & $0.679 {\pm} 0.001$ & $0.671 {\pm} 0.001$ & $0.711 {\pm} 0.001$ & $0.726 {\pm} 0.007$ & $0.697 {\pm} 0.002$ & $0.751 {\pm} 0.003$ & $92.82 {\pm} 0.43$ \\
G4.2-3B & adult & 1 & $0.663 {\pm} 0.002$ & $0.643 {\pm} 0.001$ & $0.693 {\pm} 0.002$ & $0.704 {\pm} 0.007$ & $0.676 {\pm} 0.003$ & $0.751 {\pm} 0.003$ & $90.02 {\pm} 0.47$ \\
G4.2-3B & buddy & $\infty$ & $0.825 {\pm} 0.003$ & $0.645 {\pm} 0.002$ & $0.832 {\pm} 0.003$ & $0.804 {\pm} 0.005$ & $0.777 {\pm} 0.003$ & $0.846 {\pm} 0.001$ & $91.85 {\pm} 0.34$ \\
G4.2-3B & buddy & 10 & $0.827 {\pm} 0.004$ & $0.798 {\pm} 0.003$ & $0.818 {\pm} 0.004$ & $0.797 {\pm} 0.005$ & $0.810 {\pm} 0.004$ & $0.846 {\pm} 0.001$ & $95.78 {\pm} 0.45$ \\
\bottomrule
\end{tabular}
\end{adjustbox}
\end{table*}

\begin{table*}
\centering
\footnotesize
\caption{Quantities derived at run time in the DP runs, for each dataset and target $\varepsilon$ (Appendix~\ref{app:derived}).}
\label{tab:app_dp}
\begin{adjustbox}{max width=\textwidth,center}
\begin{tabular}{lrrrrrrrr}
\toprule
Dataset & $n$ & $\delta$ & $B$ & $q_a$ & $T$ & Target $\varepsilon$ & $\sigma$ & Achieved $\varepsilon$ \\ \midrule
adult & 26{,}048 & $3.84\times10^{-6}$ & 521 & 0.020 & 250 & 10 & 0.598 & 9.940 \\
 adult & 26{,}048 & $3.84\times10^{-6}$ & 521 & 0.020 & 250 & 5 & 0.769 & 4.995 \\
 adult & 26{,}048 & $3.84\times10^{-6}$ & 521 & 0.020 & 250 & 3 & 0.940 & 2.986 \\
 adult & 26{,}048 & $3.84\times10^{-6}$ & 521 & 0.020 & 250 & 1 & 1.660 & 0.982 \\
buddy & 12{,}053 & $8.30\times10^{-6}$ & 241 & 0.020 & 255 & 10 & 0.584 & 9.992 \\
 buddy & 12{,}053 & $8.30\times10^{-6}$ & 241 & 0.020 & 255 & 5 & 0.754 & 4.931 \\
 buddy & 12{,}053 & $8.30\times10^{-6}$ & 241 & 0.020 & 255 & 3 & 0.914 & 2.993 \\
 buddy & 12{,}053 & $8.30\times10^{-6}$ & 241 & 0.020 & 255 & 1 & 1.582 & 0.994 \\
cardio & 44{,}800 & $2.23\times10^{-6}$ & 896 & 0.020 & 250 & 10 & 0.608 & 9.810 \\
 cardio & 44{,}800 & $2.23\times10^{-6}$ & 896 & 0.020 & 250 & 5 & 0.780 & 4.985 \\
 cardio & 44{,}800 & $2.23\times10^{-6}$ & 896 & 0.020 & 250 & 3 & 0.953 & 2.993 \\
 cardio & 44{,}800 & $2.23\times10^{-6}$ & 896 & 0.020 & 250 & 1 & 1.709 & 0.972 \\
credit & 22{,}500 & $4.44\times10^{-6}$ & 450 & 0.020 & 250 & 10 & 0.595 & 9.969 \\
 credit & 22{,}500 & $4.44\times10^{-6}$ & 450 & 0.020 & 250 & 5 & 0.767 & 4.985 \\
 credit & 22{,}500 & $4.44\times10^{-6}$ & 450 & 0.020 & 250 & 3 & 0.938 & 2.974 \\
 credit & 22{,}500 & $4.44\times10^{-6}$ & 450 & 0.020 & 250 & 1 & 1.641 & 0.991 \\
\bottomrule
\end{tabular}
\end{adjustbox}
\end{table*}

\clearpage
\end{document}